\documentclass[preprint,12pt,3p,authoryear]{elsarticle}

\usepackage{amssymb}
\usepackage{amsmath}
\usepackage{comment}
\usepackage{natbib}

\usepackage{doi}
\usepackage{xcolor}
\usepackage{enumitem}
\usepackage{multirow}
\usepackage{pgfplots}
\usepackage{array}

\usepackage{booktabs}
\usepackage{subcaption}
\usepackage{amsmath}
\usepackage{algorithm}
\usepackage{algpseudocode}

\definecolor{darkgreen}{rgb}{0.0, 0.3, 0.0}

\journal{ArXiv}
\begin{document}

\begin{frontmatter}
\fntext[label2]{Corresponding author: steffen.bakker@ntnu.no}

\title{Scheduling of driver activities for long-distance electric truck operations under uncertainty}

\author[inst1]{Céline Pagnier}
\author[inst2]{Margaux Nattaf}
\author[inst2]{Marie-Laure Espinouse}
\author[inst3]{Cyrille Briand}
\author[inst1, label1]{Steffen J.S. Bakker}

\affiliation[inst1]{organization={Department of Industrial Economics and Technology Management, Norwegian University of Science and
Technology},
            addressline={Alfred Getz veg 3},
            city={Trondheim},
            postcode={NO-7491},
            country={Norway}}
\affiliation[inst2]{organization={Univ. Grenoble Alpes, CNRS, Institute of Engineering Univ. Grenoble Alpes, G-SCOP},
            city={Grenoble},
            postcode={38000},
            country={France}}

\affiliation[inst3]{organization={Univ Toulouse, CNRS, LAAS-CNRS, Toulouse, France},
            city={Toulouse},
            postcode={31000},
            country={France}}

\begin{abstract} 
Charging during mandatory driver breaks can reduce additional route time required by battery-electric trucks in long-haul transport. However, aligning charging with these breaks becomes challenging when travel times are uncertain. We study the scheduling of driver activities for an electric truck on a multi-day, multi-customer route under the EU driving-time regulation and stochastic travel times. We formulate the problem as a sequential decision model and simulate policies ranging from simple driver-inspired heuristics to optimization-based policies that revise decisions en route.
Schedules optimized for average travel become almost always infeasible, whereas re-planning at every stop achieves average gaps of 2--5\% to a perfect-hindsight benchmark. With charging infrastructure representing EU 2030 targets, routes take about 10\% longer than with diesel, 40\% of it spent queuing and maneuvering at charging stations. Chargers of 700\,kW or more reduce the gap to diesel below 5\%, while increasing station density offers limited gains.
\end{abstract}


\end{frontmatter}


\section{Introduction} \label{intro}
Heavy-duty vehicles account for roughly a quarter of road transport CO\textsubscript{2}  emissions in the European Union \citep{shirizadeh_climate_2024}, and EU CO\textsubscript{2}  standards require new heavy-duty vehicles to reduce their emissions by 45\% in 2030 and 90\% by 2040 as compared with 2019 (EU regulation 2024/1610). Battery Electric Heavy-Duty Vehicles are the leading decarbonization pathway for the segment due to both technological maturity and economic considerations \citep{pagnier_linking_2026}. However, their use on long-distance routes is constrained by battery capacity, charging infrastructure, and regulations governing driving time, breaks, and rests.
Truck drivers in most major markets are subject to hours-of-service (HoS) regulations, such as Regulation (EC) No 561/2006 in the EU. These regulations limit driving and working time and require breaks and daily rests. Since these mandatory stops can be used for fast charging, synchronizing charging with driver break requirements is critical to keep battery-electric truck route durations close to those of diesel trucks. However, uncertain travel times and the associated variation in energy consumption can disrupt this synchronization and make a planned schedule infeasible.

HoS considerations are addressed in the truck driver scheduling problem (TDSP) literature \citep{goel_exact_2017, garaix_label-setting_2024}, while the electric vehicle routing problem (EVRP) deals with the recharging requirements of electric trucks \citep{schneider_electric_2014, desaulniers_exact_2016}. Those two fields are often studied separately, but there has been a rising interest in combining the two problems in recent years \citep{schiffer_impact_2017}. Nevertheless, existing studies consider either single-day operations \citep{brockmann_break-and-charge_2025}, or deterministic conditions \citep{steffen}. Although travel time \citep{oyola_stochastic_2018} and energy consumption uncertainty \citep{pelletier_electric_2019} have been studied in vehicle routing, to our knowledge, uncertainty has not yet been considered in the joint scheduling of charging, breaks, and daily rests, despite its potential impact on regulatory compliance.

This paper studies the joint scheduling of driver activities and charging for a battery electric truck on a fixed long-haul route with multiple customer stops, under stochastic travel times. The decisions are where and for how long to charge, where to take breaks and daily rests (including split breaks, reduced rests, and extended driving allowances), to minimize route duration while respecting the HoS regulation, battery limits, and customer service windows.
We formulate the problem as a sequential decision problem and evaluate scheduling policies in a discrete-event simulator. We compare policies with three levels of scheduling flexibility: fixing the full schedule before departure, fixing stop locations while adapting their timing and duration en route, and revising both locations and timing at every stop. These policies represent different operational needs, from knowing all stops and daily rests in advance to adjusting the schedule as travel conditions unfold.

We investigate how scheduling decisions and charging conditions affect the efficiency and reliability of long-haul electric truck operations under uncertainty. Our research questions are:
(i) How do scheduling policies with different levels of flexibility perform in terms of route duration and feasibility under travel-time uncertainty?
(ii) How do battery capacity, charging power, and station spacing affect the additional route time relative to diesel trucks?

Our contributions are threefold. First, we formulate a sequential decision model integrating driver regulations, nonlinear partial charging, and travel-time uncertainty, with energy consumption linked to realized speed. Second, we compare robust, two-stage stochastic, greedy, and rolling-horizon policies in a common simulation framework, evaluating route duration, feasibility, and customer time-window compliance. Third, we quantify the additional route time associated with electrification and examine how it depends on vehicle capabilities and charging infrastructure.

Our results highlight two main findings. The rolling-horizon policy is promising because adapting decisions en route achieves route durations close to the perfect-hindsight benchmark while maintaining a low rate of infeasibility. Route-time premiums can remain low when battery capacity and charging power allow sufficient energy to be replenished during mandatory breaks. Premiums rise sharply when these conditions are not met.

The remainder of the paper is organized as follows. Section~\ref{sec:litreview} reviews the literature. Sections~\ref{sec:problem_definition}-\ref{sec:method} present the problem, model, and scheduling policies, while Section~\ref{sec:exp} describes the experimental design. 
Sections~\ref{sec:results}~and~\ref{sec:additional_protocol} report the computational results and managerial implications, and Section \ref{section:conclusion} concludes.


\section{Literature review} \label{sec:litreview}
Our problem combines elements from three research areas: truck driver scheduling, electric vehicle routing with charging constraints, and sequential decision-making under uncertainty. We review each in turn and position our contribution.

\subsection{The truck driver scheduling problem}

The truck driver scheduling problem (TDSP) consists of finding a driver schedule that satisfies HoS regulations, while optimizing objectives such as route duration or transportation cost.

HoS constraints were first integrated into a scheduling model by \citet{xu_solving_2003} under US rules. Under EU rules, exact and heuristic labeling methods have been developed for formulations of the problem as a shortest path problem with resource constraints \citep{drexl_labelling_2010, goel_vehicle_2009, goel_truck_2010, prescott-gagnon_european_2010}. \citet{goel_exact_2017} developed an exact branch-and-price method, subsequently accelerated through bidirectional labeling by \citep{tilk_bidirectional_2020}. \citet{garaix_label-setting_2024} develop a label-setting algorithm for the weekly TDSP with a comprehensive representation of EU regulations, including the night-work rule. While most of the TDSP literature assumes that breaks and rests can be taken anywhere along the route, \citet{vital_scheduling_2021} argue that the availability of authorized truck parking should be explicitly modeled. Limited parking availability may force drivers to stop early or park illegally to comply with driving-time limits. A recent study for the European Commission identifies an EU-wide shortage of safe and secure truck parking that is unlikely to be resolved by 2040\citep{panteia_study_2025}.

\subsection{The electric vehicle routing problem}

The electric vehicle routing problem (EVRP) accounts for the limited range of battery electric vehicles and their need for en-route charging \citep{erdelic_survey_2019}. Exact approaches to the EVRP often use branch-and-price methods. The master problem selects vehicle routes, while the pricing problem generates feasible routes through a shortest-path problem with resource constraints, including battery state of charge \citep{desaulniers_exact_2016}.

Partial recharging has received considerable attention \citep{felipe_heuristic_2014, desaulniers_exact_2016}, and can potentially reduce route duration \citep{keskin_partial_2016}. While most studies assume a linear charging function, \citet{montoya_electric_2017} model a more realistic concave charging function.
However, most EVRP research focuses on light-duty vehicles in urban or regional settings, whose operating conditions differ from those of long-haul electric trucks. 

\subsection{Joint scheduling of driver activities and vehicle charging}
Despite the practical importance of long-haul battery electric truck operations, few studies integrate HoS regulations and battery energy management in a single optimization model. \citet{bai_rollout-based_2023} jointly optimize charging and rest decisions for an electric truck on a prescribed route. They formulate a bilinear MIP minimizing total route cost (charging plus rest time) and develop a rollout-based approximate solver that scales linearly with the number of stations, validated on Swedish road network data.
\citet{cheng_is_2024} synchronize charging with the breaks and daily rests required by the US Hours-of-Service regulations on multi-day line-haul corridors, and compare the resulting operating cost and journey time with those of a diesel truck. In their model, the truck charges only during breaks and rests and always to a full battery, and the expected waiting time at a station is a fixed parameter derived from a queuing model. On four US corridors, the electric truck needs 16 to 32\% more time than the diesel truck, and their sensitivity analysis shows that doubling the battery capacity from 300~kWh reduces this delay by about 65\%.
 \citet{brockmann_break-and-charge_2025} develop a mathematical programming model that synchronizes charging and driver breaks under EU HoS regulations. They validate the model on real-world data for single-day-routes in northwest Germany, but do not consider daily rests. Their results show that charging during mandatory breaks can allow electric trucks to match diesel route durations. \citet{wan_long-haul_2024} study charging planning for long-haul electric truck with time and energy flexibility, proposing a mixed-integer model for opportunity charging at routine stops. \citet{su_optimizing_2025} introduce a stage-expanded graph for minimizing the carbon footprint of long-haul electric truck operations, simultaneously optimizing path, speed, and charging, and show that the optimized charging strategy further increases the emissions benefits of electrification.  \citet{steffen} extend a labeling-based driver scheduling framework to incorporate charging constraints, providing exact solutions and demonstrating the benefits of partial charging on multi-day routes.
However, these studies assume deterministic conditions and optimize schedules before departure, without accounting for uncertainty revealed during the journey.

\subsection{Scheduling under uncertainty in electric trucking}
Travel time uncertainty in long-haul road freight creates two risks: an HoS violation when accumulated driving or working time exceeds its limit before a scheduled break, and battery depletion when a leg uses more energy than planned. While stochastic EVRP models have addressed energy consumption uncertainty \citep{pelletier_electric_2019} and queuing uncertainty at chargers \citep{keskin_simulation-based_2021}, they do not consider HoS regulations. \citet{alcaraz_online_2022} address the first risk for diesel trucks on fixed long-haul routes under the EU HoS regulation, with uncertain travel and service times. However, their objective penalizes late deliveries, reduced rests and extended shifts rather than minimizing route duration, and their model allows breaks and rests anywhere along the route. To our knowledge, the joint effects of travel-time uncertainty on HoS compliance and energy feasibility remain unexplored.

Problems in which decisions adapt to the current state, as uncertainty is revealed, fit the sequential decision framework described by \citet{powell_unified_2019}. When computing an optimal policy is impractical, decisions can be guided by rule-based heuristics or approximate look-ahead policies. Rolling-horizon methods, for example, repeatedly optimize the remaining schedule as new information becomes available\citep{glomb_rolling-horizon_2022}. Related sequential policies have been applied to dynamic vehicle routing \citep{pillac_review_2013}. In particular, the online policy of \citet{alcaraz_online_2022} evaluates candidate break and rest decisions by simulating the remainder of the route using a rule-based base policy.

\subsection{Positioning of the present study}

Table~\ref{tab:litreview} compares the present study with the most closely related papers. This work is the first to jointly model full EU HoS (including split-break sequencing and weekly exceptions), partial fast-charging with a nonlinear charging curve, and multiple customer stops with soft time windows on a fixed long-haul route with stochastic travel times.

\begin{table}[htbp]
\centering
\caption{Positioning of the present work in the literature.}
\label{tab:litreview}
\scriptsize
\setlength{\tabcolsep}{3.5pt}
\resizebox{\textwidth}{!}{%
\begin{tabular}{ll c c p{1.8cm} p{1.5cm} c c}
\toprule
\textbf{Ref.}
    & \textbf{Model}
    & \textbf{Instances}
  & \textbf{HoS}
  & \textbf{Charging}
  & \textbf{Route length}
  & \textbf{TW}
  & \textbf{Uncertainty}\\
\midrule

\citet{goel_exact_2017} & VRP & B. & $\checkmark$  & $-$ & Multi-days & Hard & $-$\\
\citet{schiffer_impact_2017} & VRP & B. & $\checkmark$ & Partial $+$ NL  & Day  & $-$ & $-$ \\
\citet{montoya_electric_2017} & VRP & B. & $-$ & Partial + NL & Day  & Hard & $-$\\
\citet{keskin_simulation-based_2021} & VRP  & B. & $-$ & Partial + L & Multi-days & Hard & Charger queues\\
\citet{garaix_label-setting_2024} & TDSP  & B. & $\checkmark$  & $-$  & Multi-days & Hard & $-$\\
\citet{alcaraz_online_2022} & TDSP & Case study & $\checkmark$ & $-$ & Multi-days & Soft & Travel + service time\\
\citet{bai_rollout-based_2023}  & TDSP  & Case study & $\checkmark$ & Partial $+$ L & Day & $-$ & $-$\\
\citet{brockmann_break-and-charge_2025} & TDSP & Single route & $\checkmark$ & Partial $+$ NL  & Day  & $-$ & $-$ \\
\citet{steffen} & TDSP & B. & $\checkmark$ & Partial $+$ L  & Multi-days  & $-$ & $-$ \\

\midrule
This paper
& TDSP
    & B.
  & $\checkmark$
  & {Partial$+$NL}
  & {Multi-days}
  & {Soft}
  & Travel time\\
\bottomrule
\end{tabular}}
\par\smallskip
\begin{minipage}{\textwidth}
\footnotesize
\textbf{Charging}: L/NL: linear/non-linear charging function.
\textbf{TW}: customer time windows.
\textbf{B.}: Representative benchmark instances
\end{minipage}
\end{table}

\section{Problem definition}
\label{sec:problem_definition}
The stochastic electric truck driver scheduling problem considers the joint scheduling of vehicle charging and driver breaks and rests on a fixed long-haul route with uncertain travel times.

\subsection{Route and customers} \label{sec:routes}
A route consists of a known sequence of candidate stops (charging stations and rest areas) and mandatory customer stops along a prescribed itinerary. Charging is only possible at charging stations, while breaks and rests can also be taken at customer locations and at rest areas along the route.
The travel time of each leg between stops is stochastic, with a known distribution that has bounded support and a mean equal to the nominal travel time. Travel times are independent across legs. The truck is assumed to drive at constant speed on each leg: since leg distances are known, the realized travel time of a leg determines its realized average speed, from which the realized energy consumption is derived.

At each customer location, the driver performs a loading or unloading operation with a known duration.
Each customer has a soft time window. These windows represent the period during which the truck is expected at the customer's depot and handling staff are scheduled for loading or unloading. A truck arriving outside its window is not turned away, since most depots operate around the clock, but its unplanned arrival may disrupt operations, for example because fewer staff are available, which lengthens the service \citep{Fu01052008}. We represent this by adding a fixed time penalty to the route duration whenever a customer is served outside its window, regardless of how early or late service begins.
Furthermore, to reflect real life practices, service begins immediately upon arrival, whether or not the window is open. Any break or rest taken at a customer stop occurs after service.

\subsection{Charging operations} \label{sec:charging}
The electric truck has a battery of fixed capacity, and its energy consumption is modeled using a speed-dependent energy consumption rate (ECR) curve, expressed in kWh/km. At each charging station (CS) stop, the driver may charge the battery either partially or fully, and multiple charging stops are permitted throughout the route. Charging is not allowed during customer service operations.

En route, the truck can only charge at high-power charging stations along the corridor. Overnight charging at public parking areas is not considered. This assumption gives an upper bound on the route duration of the electric truck. It also represents situations where overnight chargers are unavailable because there are few of them and demand is high, as is currently the case.
We consider queues at each CS, with waiting times known before departure, as done in \citep{cheng_is_2024}. This comes from the real-time occupancy data that operators of public chargers in the EU must publish (Regulation (EU) 2023/1804, Art. 20), from which expected waiting times can be estimated.

\subsection{HoS regulations} \label{sec:hos} \label{sec:synchro}
Throughout the paper, a break is an interruption of driving within a shift, whereas a rest separates two shifts. The remainder of this section describes Regulation (EC) No 561/2006 and Directive 2002/15/EC (omitting nigh-work limits), which apply in Europe, but the modeling framework can be generalized to other HoS regulations.
Driving time counts only the periods when the truck is moving, while working time also includes customer service, station access and maneuvering, queuing, and charging not covered by a simultaneous break. A driver may not drive more than 4.5 h without taking a break of at least 45 min, which may be split into 15 min followed by 30 min. Shift driving time is limited to 9 h, extendable to 10 h twice a week. A daily rest of 11 h, reducible to 9 h three times between weekly rests, must be completed within 24 h of the end of the previous one, so a shift lasts at most 13 h before a regular rest and 15 h before a reduced one. We only consider routes whose weekly driving and working times stay below the weekly limits of 56 h and 60 h, so that no weekly rest is needed during the route, and assume that the route starts immediately after a weekly rest.

A charge counts as a break when it lasts at least as long as the required break duration. Otherwise, charging does not count as a break because the truck vacates the charging bay once charging ends and the break is taken afterwards, which requires an additional repositioning maneuver. We refer to this as \emph{sequential mode}. Charging combined with a daily rest is always sequential and counts as work.

\subsection{Decision process under uncertainty} \label{sec:decisions}

Upon arrival at each candidate stop, the driver observes the current state: the clock time, the energy level of the battery, the driving and working times accumulated since the last break or rest, the time elapsed since the last daily rest, etc. The driver then decides whether to charge and for how long, whether to take a break or a rest, its type and duration, and whether to combine charging with a break.
At this point, the travel times of future legs remain unknown. Only after the next leg has been driven are its actual travel time and energy consumption known.

\begin{figure} [htbp]
    \centering
    \includegraphics[width=1\linewidth]{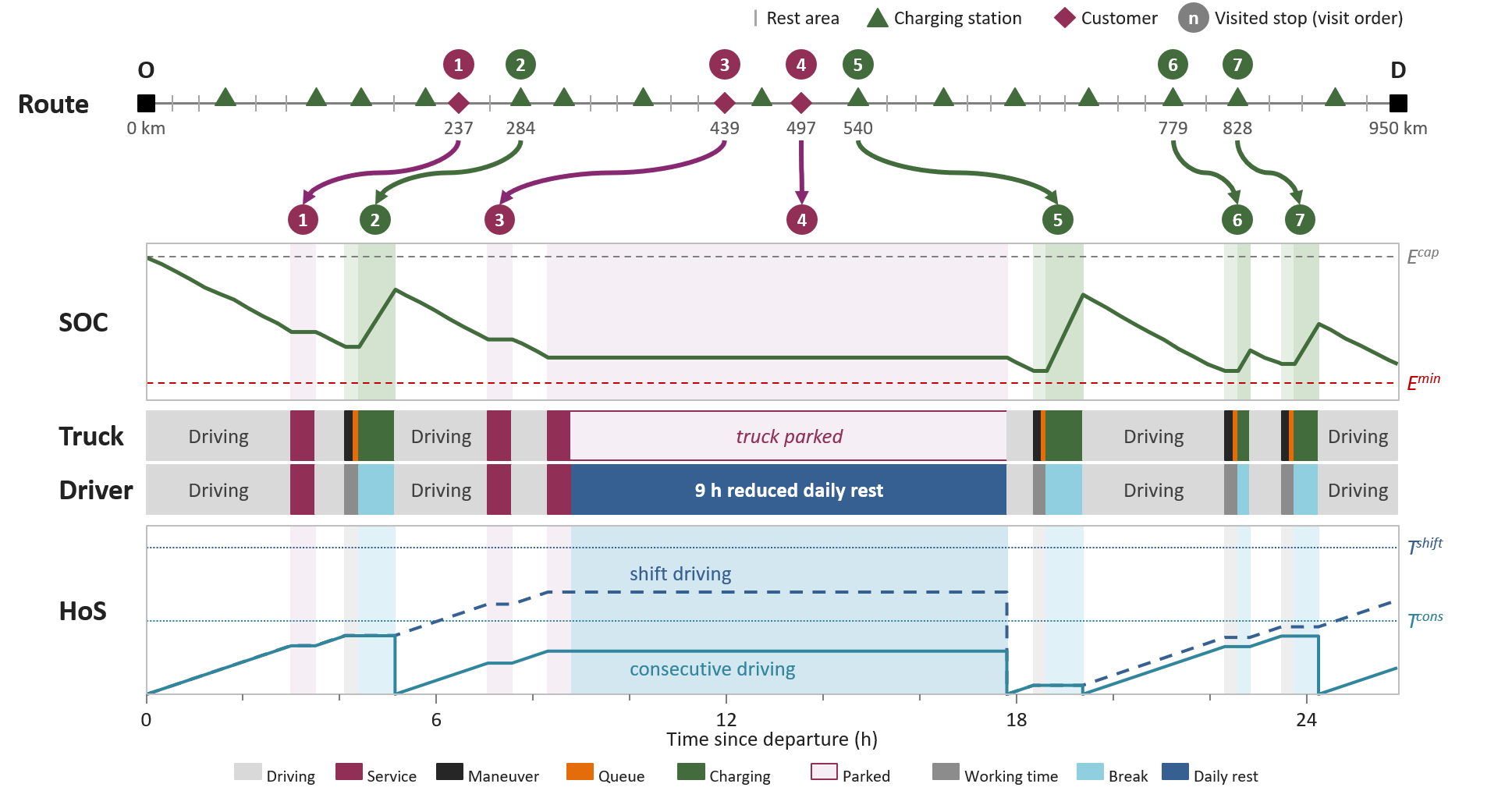}
    \caption{A schedule on a 950 km corridor with three customers.}
    \label{fig:solution}
\end{figure}

A rule mapping the observed state to a decision is called a policy. We seek a policy that minimizes the expected arrival time at the destination plus the out-of-window penalties, while keeping the energy level within the operating range of the battery and the driver within the HoS limits.
Figure~\ref{fig:solution} illustrates a feasible schedule, in which the driver stops at five charging stations and three customers. All panels share a common time axis.
The figure shows the state of charge (SOC) of the battery and the increase in time spent driving along the route. SOC decreases during driving and increases during charging. Consecutive driving reset at each break and rest and shift driving rest at the rest.

\section{Mathematical formulation} \label{sec:model}
This section formalizes the problem described in Section \ref{sec:problem_definition}. Section \ref{sec:sets} introduces the notation, Section \ref{sec:res_constraints} details the resources that describe the truck and the driver along the route, and Section \ref{sec:seqDeci} focuses on the sequential decision model. Then, Section \ref{sec:MILP} presents the deterministic model, a Mixed Integer Linear Program (MILP) which underlies most solution methods in Section \ref{sec:method}.

\subsection{Sets and parameters} \label{sec:sets}
Let the route consist of a fixed sequence of candidate and mandatory stops indexed by $i \in \mathcal{I} = \{0, 1, \ldots, N\}$, where stop $0$ is the origin and stop $N$ is the destination. The set of mandatory customer stops is $\mathcal{C} \subseteq \mathcal{I}$, and the set of candidate CS stops is $\mathcal{K} \subseteq \mathcal{I}$. Additionally, rest areas $\mathcal{L} \subseteq \mathcal{I}$ are placed along the route. The set of non-customer candidate stops $\mathcal S$ includes both charging stations and rest areas, such that  $\mathcal{C},\mathcal{K} ,\mathcal{L} $ are pairwise disjoint and $\mathcal{K} \cup \mathcal{L} = \mathcal S$. The model structure is similar to that of \citet{bai_rollout-based_2023}, adapted here to a single-vehicle fixed-route setting with multiple customer stops.

Leg $i \in {\cal I} \setminus\{N\}$ connects stop $i$ to stop $i+1$. Its average travel time is $D_i$ and its corresponding energy consumption is $E_i$. Customer $i \in \mathcal C$ requires a service time $S_i$ and has a soft time window $[W_i^a, W_i^f]$; service outside the window incurs a penalty $\beta_i$. The battery has a capacity $E^{cap}$, an initial energy level $E^0$, and a reserve $E^{\min}$. Each CS $i \in \mathcal K$ has a queuing time $Q_i$, any activity at a stop $i \in \mathcal S$ requires a maneuver time $M_i^{stop}$, and combining a charge with a break or rest sequentially at a CS requires an additional repositioning time $M_i^{seq}$.
The nonlinear charging curve is approximated by a piecewise linear function defined by $R+1$ breakpoints $(\bar E_r, \mathcal T_r)$, $r \in \mathcal R = \{0, \ldots, R\}$, where $\mathcal T_r$ is the time needed to charge from an empty battery level to energy level $\bar E_r$, following \citet{montoya_electric_2017} and illustrated in Figure \ref{fig:pwl}. Additionally, we define a minimum charging duration $\mathcal T_{\min}$.

For model re-usability with a non-UE legislation, we introduce notations for the regulations parameters described in Section~\ref{sec:hos}. We denote by $T^{drv}_{cons}$ the consecutive driving time, $T^{drv}_{sh1}$ and $T^{drv}_{sh2}$ the regular and extended shift driving time, and $T^{spr}_1$ and $T^{spr}_2$ the shift length before a regular and a reduced daily rest. The minimum durations of the breaks and rests are $T^{brk}_{b45}$, $T^{brk}_{b15}$, $T^{brk}_{b30}$, $T^{rst}_{r1}$ and $T^{rst}_{r2}$, and the weekly numbers of reduced rests and extended shifts are $\bar\rho$ and $\bar\epsilon$. Finally, $M$ denotes a large constant, an upper bound on the arrival time at the destination.

\subsection{Resource tracking} \label{sec:res_constraints}

Following the literature on shortest path problems with resource constraints \citep{irnich_shortest_2005}, we describe changes in the truck and driver states along the route through resources: quantities that are known upon arrival at each stop, change along each leg and during each stop, may be reset by some activities, and must remain within limits.

Two resources are physical: (i) the clock time $t$, and (ii) the energy level of the battery $e$, which must remain between $E^{\min}$ and $E^{cap}$. Four are regulatory resources: (i) the consecutive driving time $c$, reset by a full break, the second part of a split break or a daily rest; (ii) the shift driving time $sd$ and (iii) the shift working time $sw$, both reset by a daily rest; and (iv) the shift length $p$, i.e., the time elapsed since the end of the last daily rest. To update these counters, every minute spent at a stop is classified as work, break (including charging time credited as a break), or rest. These resources form the set $\mathcal{G}=\{t, e, c, sd, sw, p\}$, of which the subset of resources that can be reset is $\mathcal{G}^{rst}=\{c, sd, sw, p\}$.
Let $u^k_i$ denote the value of resource $k \in \mathcal G$ upon arrival at stop $i$ (Table~\ref{tab:resources}). During stop $i$, the resource changes by $\alpha^k_i$ and may then be reset, as indicated by a binary $\theta^k_i$. Along leg $i$, it changes by $\Delta^k_i$.
The value at the next stop equals the value upon arrival, plus the change during the stop, minus the amount $\ell^k_i = \theta^k_i(u^k_i + \alpha^k_i)$ removed by a reset, plus the change along the leg. The resource must lie within its window upon arrival and before any reset:
\begin{alignat}{2}
    u^k_{i+1} &= u^k_i + \alpha^k_i - \ell^k_i + \Delta^k_i, &\qquad& k \in \mathcal G,\ i \in \mathcal I \setminus \{N\} \label{eq:G_trans}\\
    \underline{u}^k &\leq u^k_i, \qquad u^k_i + \alpha^k_i \leq \overline{u}^k_i, &\qquad& k \in \mathcal G,\ i \in \mathcal I \label{eq:G_win}
\end{alignat}

The value $u^k_i + \alpha^k_i - \ell^k_i$ is thus the value of resource $k$ upon departure from stop $i$; for instance, $u^e_i + \alpha^e_i$ is the energy level upon departure.
\ref{section:appendix1} specifies these constraints for each resource used in the model, using the notation in Table~\ref{tab:resources}.

\subsection{Sequential decision model and simulation framework} \label{sec:seqDeci}
We formalize the decision process of Section~\ref{sec:decisions} using the modeling framework of \citet{powell_unified_2019}, with the following elements:

\begin{enumerate}
    \item \textbf{States.} At each decision point $i$ (a candidate stop in our setting), the vehicle arrives with a known state $\Gamma_i = \big( (u_i^k)_{k \in \mathcal G},\ \phi_i,\ n_i^{r2},\ n_i^{\epsilon} \big)$ that summarizes the state of each tracked resource, the split-break flag $\phi_i$, equal to 1 if the first part of a split break has been taken since the last reset of the consecutive driving time, and the numbers of reduced rests $n_i^{r2}$ and extended shifts $n_i^{\epsilon}$ already used.
    \item \textbf{Decisions.} An action $a_i$ consists of: a charging decision $y_i \in \{0,1\}$ (possible only if $i \in \mathcal K$) with charging duration $\tau_i^c$; a break type, encoded by the binary indicators $x_i^{b15}, x_i^{b30}, x_i^{b45}$, with additional break duration $\tau_i^b$; a rest type, encoded by $\rho_i^{r1}$ (regular) and $\rho_i^{r2}$ (reduced), with rest duration $\tau_i^r$; and the sequential-mode indicator $\sigma_i$, equal to 1 when a charge and a break or rest are performed one after the other. We consider only feasible actions: charging only at a CS, at most one break or rest type per stop, a second split-break part only if $\phi_i = 1$, and a reduced rest or an extended shift only if the corresponding budget is not exhausted.
\item \textbf{Policy.} A policy $\pi$ is a rule mapping the state of the truck at a decision point to an action taken by the driver, $a_i = A^\pi(\Gamma_i)$.
    \item \textbf{Realized information.} Once the action $a_i$ has been chosen and executed, the uncertainty on the next leg is revealed. It is modeled by a random multiplier applied to the nominal travel time,
\begin{equation}
\tilde D_i = D_i,\xi_i, \qquad \xi_i \in [\underline\xi, \overline\xi], \qquad \mathbb E[\xi_i] = 1, \qquad i \in \mathcal I \setminus {N},
\label{eq:multiplier}
\end{equation}
where the multipliers $\xi_i$ are independent and identically distributed. The realized energy consumption follows from the realized speed $d_i/\tilde D_i$:
\begin{equation}
\tilde E_i = d_i \cdot \mathrm{ECR}\bigl(d_i/\tilde D_i\bigr).
\label{eq:energy}
\end{equation}
The distribution used in the experiments is given in Section~\ref{sec:exp}.
\item \textbf{Transitions.} Once both the action and realized travel time for the next leg are known, the state of the truck is updated using the transition function. The resources follow the transition \eqref{eq:G_trans} with the realized travel time $\tilde D_i$ and energy $\tilde E_i$ in place of $D_i$ and $E_i$.
\end{enumerate}

\begin{figure} [h!]
    \centering
    \includegraphics[width=1\linewidth]{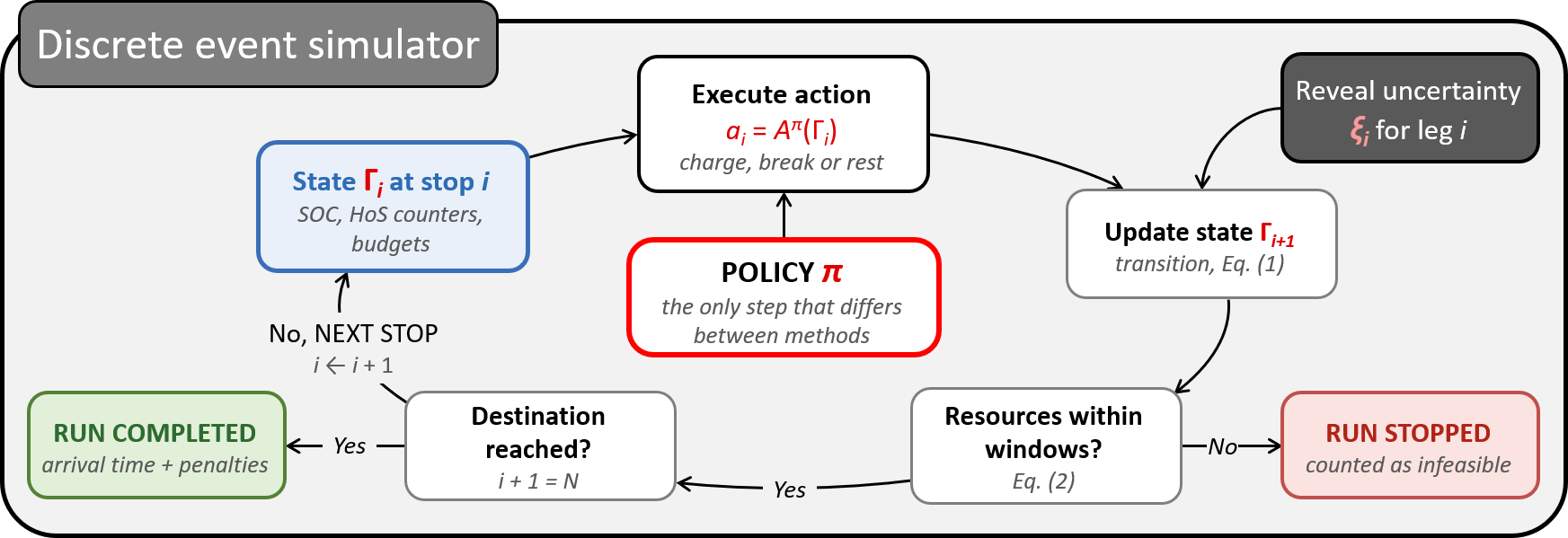}
    \caption{The discrete-event simulator to evaluate policies.}
    \label{fig:simulation_decision_selector}
\end{figure}

Each policy is evaluated in the discrete-event simulator of Figure~\ref{fig:simulation_decision_selector}, which executes the sequential decision process stop by stop along the route under a given travel-time realization. All policies face the same travel-time realizations, so that differences in outcome come from the policies alone. A run that reaches the destination is scored by its route duration plus the out-of-window penalties, while a run in which a resource falls outside its window is stopped and recorded as infeasible.
Most of these policies select actions by solving a deterministic problem over the full route or part of it, with travel times fixed in different ways.

\subsection{Deterministic model} \label{sec:MILP}
When the travel time of every leg is known before the route is executed, the sequential decision model becomes deterministic, and the actions at all stops can be optimized. We formulate this deterministic monolithic model as a MILP: the actions of Section \ref{sec:seqDeci} become decision variables, and the resources follow \eqref{eq:G_trans}--\eqref{eq:G_win} at every stop.
The complete formulation is provided in \ref{section:appendix1}. Table \ref{tab:notation-mini2} summarizes all variables used in this section.

\begin{table}[h]
\centering
\footnotesize
\caption{Summary of decision variables.}
\label{tab:notation-mini2}
\begin{tabular}{p{0.25\linewidth}p{0.68\linewidth}}
\toprule
\multicolumn{2}{l}{\textbf{Variables}}\\
\midrule
$u_i^k$, $\ell_i^k \geq 0$ & Value of resource $k$ upon arrival at stop $i$ and amount removed by a reset at stop $i$.\\
$\alpha_i^k, \Delta_i^k, \theta_i^k$ & Change of resource $k$ during stop $i$ and along leg $i$, and reset indicator. \\

$\delta_i \in \{0,1\}$ & 1 if service at customer $ i \in \mathcal{C}$ starts outside its window.\\

$y_i \in \{0,1\}$ & 1 if the truck charges at stop $ i \in \mathcal{K}$.\\
$\tau_i^c \geq 0$ & Charging duration at stop $ i \in \mathcal{K}$.\\

$x_i^{b45}, x_i^{b15}, x_i^{b30} \in \{0,1\}$ & Break type indicators at stop $i$. \\
$\phi_i \in \{0,1\}$&  1 if the first part of a split break has been taken since the last driving reset.\\
$\tau_i^{b} \geq 0$& Break time beyond charging at stop $i$. \\
$\hat{\tau}_i^{b} \geq 0$& Break duration credited for HoS purposes. \\
$g_i \geq 0$ & Charging time credited as break at stop $i$. \\
$\sigma_i \in \{0,1\}$ & 1 if CS $i$ operates in sequential mode.\\

$\rho_i^{r1}, \rho_i^{r2} \in \{0,1\}$& Rest type indicators at stop $i$.\\
$\tau_i^r \geq 0$& Rest duration at stop $i$.\\

\bottomrule
\multicolumn{2}{l}{{\footnotesize Abbreviations: HoS = Hours-of-service, CS = Charging station}}\\
\end{tabular}
\end{table}

\subsubsection{Objective function}
The objective minimizes the arrival time at the destination plus a fixed penalty $\beta_i$ for every customer serviced outside its window.
\begin{equation}
    \min \quad u_N^t +  \sum_{i \in \mathcal C} \beta_i \delta_i
\end{equation}

Constraint~\eqref{eq:tw_soft} activates the out-of-window indicator $\delta_i$ whenever service starts before the window opens or after it closes. Since service starts upon arrival, the window applies to the arrival time $u_i^t$. $M$ is an upper bound on the arrival time at the destination.
\begin{equation}
    W_i^{a} - M \delta_i \leq u_i^t \leq W_i^{f} + M \delta_i,
    \qquad \, i \in \mathcal{C}
    \label{eq:tw_soft}
\end{equation}

\subsubsection{Breaks and rests} \label{sec:breaks}
To simplify the following constraints, we define $\rho_i = \rho_i^{r1} + \rho_i^{r2} \in \{0,1\}$ as the rest indicator, $x_i = x_i^{b45} + x_i^{b15} + x_i^{b30} \in \{0,1\}$ as the break indicator, and $ \underline b_i = T^{brk}_{b45}x^{b45}_i + T^{brk}_{b15}x^{b15}_i + T^{brk}_{b30}x^{b30}_i$ as the required minimum duration of the break declared at stop $i$.

Constraint~\eqref{eq:one_act} ensures that at most one type of break or rest activity is declared at each stop. Constraints~\eqref{eq:brk}--\eqref{eq:rst} impose the minimum effective break duration and the minimum rest duration of the declared type.
\begin{alignat}{2}
    x_i    + \rho_i &\leq 1,
    &\qquad& \, i \in \mathcal{I}
    \label{eq:one_act}\\
    \hat{\tau}_i^b &\geq \underline b_i, &\qquad& i \in \mathcal{I} \label{eq:brk}\\
    \tau_i^r &\geq T^{rst}_{r1}\, \rho_i^{r1} + T^{rst}_{r2}\, \rho_i^{r2}, &\qquad& i \in \mathcal{I} \label{eq:rst}
\end{alignat}
The remaining regulatory logic follows standard formulations in the truck driver scheduling literature \citep{goel_truck_2010, garaix_label-setting_2024} and is given in \ref{section:appendix1}: break and rest durations are zero when no such activity is declared, the second part of a split break requires that the first part has been taken since the last reset, and the weekly budgets limit the number of reduced rests and extended shifts.

\subsubsection{Charging and its synchronization with breaks} \label{sec:sync}

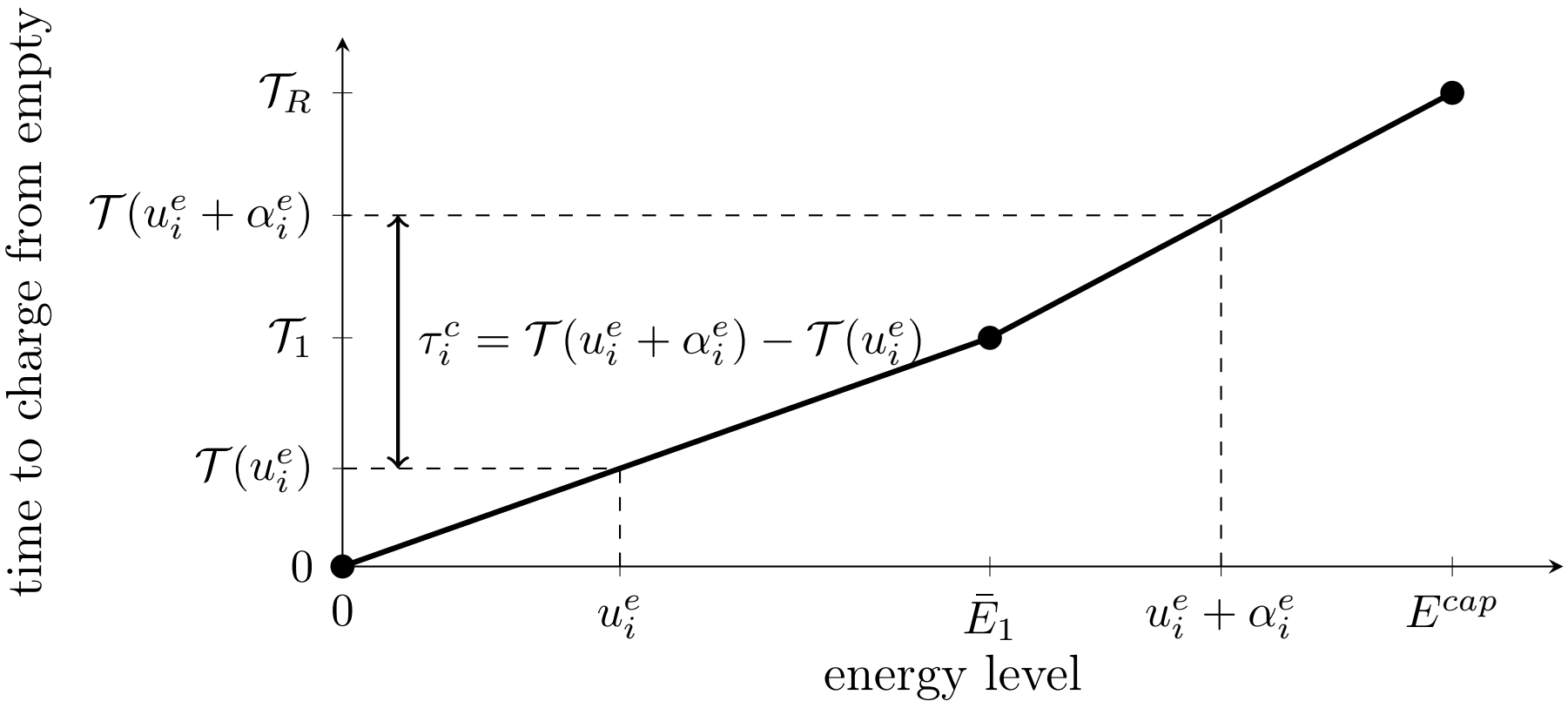
\begin{figure}[h!]
\centering
\begin{tikzpicture}
\begin{axis}[
  width=0.66\linewidth, height=5.6cm,
  axis lines=left, xmin=0, xmax=1.32, ymin=0, ymax=1.62,
  xtick={0,0.3,0.7,0.95,1.2}, xticklabels={$0$,${u^e_i}$,$\bar E_1$,${u^e_i+\alpha^e_i}$,$E^{cap}$},
  ytick={0,0.3,0.7,1.075,1.45}, yticklabels={$0$,$\mathcal T({u^e_i})$,$\mathcal T_1$,$\mathcal T({u^e_i+\alpha^e_i})$,$\mathcal T_R$},
  xlabel={\color{black}energy level}, ylabel={\color{black}time to charge from empty},
  ylabel near ticks,
  xticklabel style={font=\footnotesize,color=black}, yticklabel style={font=\footnotesize,color=black},
  every axis label/.append style={font=\small},
  axis line style={black}, tick style={black}
]
\addplot[black, very thick, mark=*, mark options={fill=black}] coordinates {(0,0) (0.7,0.7) (1.2,1.45)};
\addplot[black, dashed] coordinates {(0.3,0) (0.3,0.3) (0,0.3)};
\addplot[black, dashed] coordinates {(0.95,0) (0.95,1.075) (0,1.075)};
\draw[black, <->, thick] (axis cs:0.06,0.3) -- (axis cs:0.06,1.075) node[midway, right, font=\footnotesize] {$\tau^c_i = \mathcal T({u^e_i+\alpha^e_i})-\mathcal T({u^e_i})$};
\end{axis}
\end{tikzpicture}
\caption{Piecewise linear charging function with breakpoints $\bar E_0 = 0$, $\bar E_1 $ and $\bar E_2 = E^{cap}$. Above $\bar E_1$ the charging power decreases, so each additional kWh takes longer. The charging duration $\tau^c_i$ between the arrival and departure energy levels is read on the vertical axis.}
\label{fig:pwl}
\end{figure}

This subsection contains the constraints specific to electric trucks, which synchronize charging with the driver activities. Constraint~\eqref{eq:chg_act} ensures that a positive charging duration can only occur when $y_i=1$, and that any charging session meets the minimum charging duration. The charging duration is given by the piecewise linear interpolation of the breakpoints $(\bar E_r, \mathcal T_r)$ illustrated in Figure~\ref{fig:pwl}, evaluated at the departure and arrival energy levels \eqref{eq:chg_fn}. It follows the convex-combination formulation of \citet{montoya_electric_2017} and is detailed in \ref{sec:app_pwl}.

\begin{alignat}{2}
    \mathcal{T}_{\text{min}} y_i &\leq \tau_i^c \leq \mathcal{T}_R\, y_i,
    &\qquad& \, i \in \mathcal{K}
    \label{eq:chg_act}\\
    \tau_i^c &= \mathcal T(u^e_i+\alpha^e_i) - \mathcal T(u_i^e), &\qquad& i \in \mathcal K \label{eq:chg_fn}
\end{alignat}

At a CS stop, charging time may count toward HoS break requirements only when a break is declared and runs in parallel with charging ($x_i = 1$, $\sigma_i = 0$), which defines the credited charging time $g_i$ in \eqref{eq:g}, linearized in \ref{sec:app_credit}.
The effective break duration $\hat \tau_i^b$ is then the credited charging time plus any additional break time \eqref{eq:bhat}, with $g_i = 0$ outside charging stations.
\begin{alignat}{2}
    g_i &= \tau_i^c\, x_i\, (1 - \sigma_i), &\qquad& i \in \mathcal K \label{eq:g}\\
    \hat{\tau}_i^b &= g_i+ \tau_i^b, &\qquad& \, i \in \mathcal{I}
    \label{eq:bhat}
\end{alignat}

Sequential mode $\sigma_i$ is possible only when charging occurs \eqref{eq:sigma1}. It is forced whenever charging coexists with a rest \eqref{eq:sigma2}, since the truck must vacate the charging bay before a rest, and it is forced whenever a break is declared that the charge does not fully cover \eqref{eq:sigma3}, since the driver must then take the break separately after charging. In \eqref{eq:sigma3}, if the credited charge $g_i$ (equivalently, since $g_i = \tau^c_i$ under simultaneous breaks, the charge itself) falls short of the required minimum $\underline b_i$, $\sigma_i$ is forced to 1, and \eqref{eq:g} then sets $g_i = 0$ so that the full break is taken after charging.
\begin{alignat}{2}
    \sigma_i &\leq y_i, &\qquad& i \in \mathcal{K}
    \label{eq:sigma1}\\
    \sigma_i &\geq y_i + \rho_i - 1, &\qquad& i \in \mathcal{K}
    \label{eq:sigma2}\\
    \sigma_i &\geq \frac{\underline b_i - \tau^c_i}{T^{brk}_{b45}} - (1 - y_i), &\qquad& i \in \mathcal{K}
    \label{eq:sigma3}
\end{alignat}

\section{Solution methods and policies} \label{sec:method}
The policies compared in this study differ in how much of the schedule is fixed before departure. For example, knowing the stops in advance lets drivers plan where to spend the night or coordinate their breaks with colleagues.
A driver with full flexibility can rely on a rolling-horizon look-ahead policy (LA, Section \ref{sec:RHLA}) that updates the schedule at every candidate stop.
The greedy heuristic (Section \ref{sec:greedy}) represents a driver who plans nothing in advance and stops only when forced to.
A robust plan (RO, Section \ref{sec:ro}) fixes the whole schedule before the route begins.
Finally, a two-stage stochastic program (2SP, Section \ref{sec:sp}) fixes the location of each activity before departure and adapts its timing en route.
All policies are evaluated in the discrete-event simulator of Section \ref{sec:seqDeci}, against the perfect-hindsight oracle of Section \ref{sec:oracle}, which is a benchmark rather than a policy.


\subsection{Rolling-horizon look-ahead policy} \label{sec:RHLA}
\begin{figure}[h!]
    \centering
    \includegraphics[width=1\linewidth]{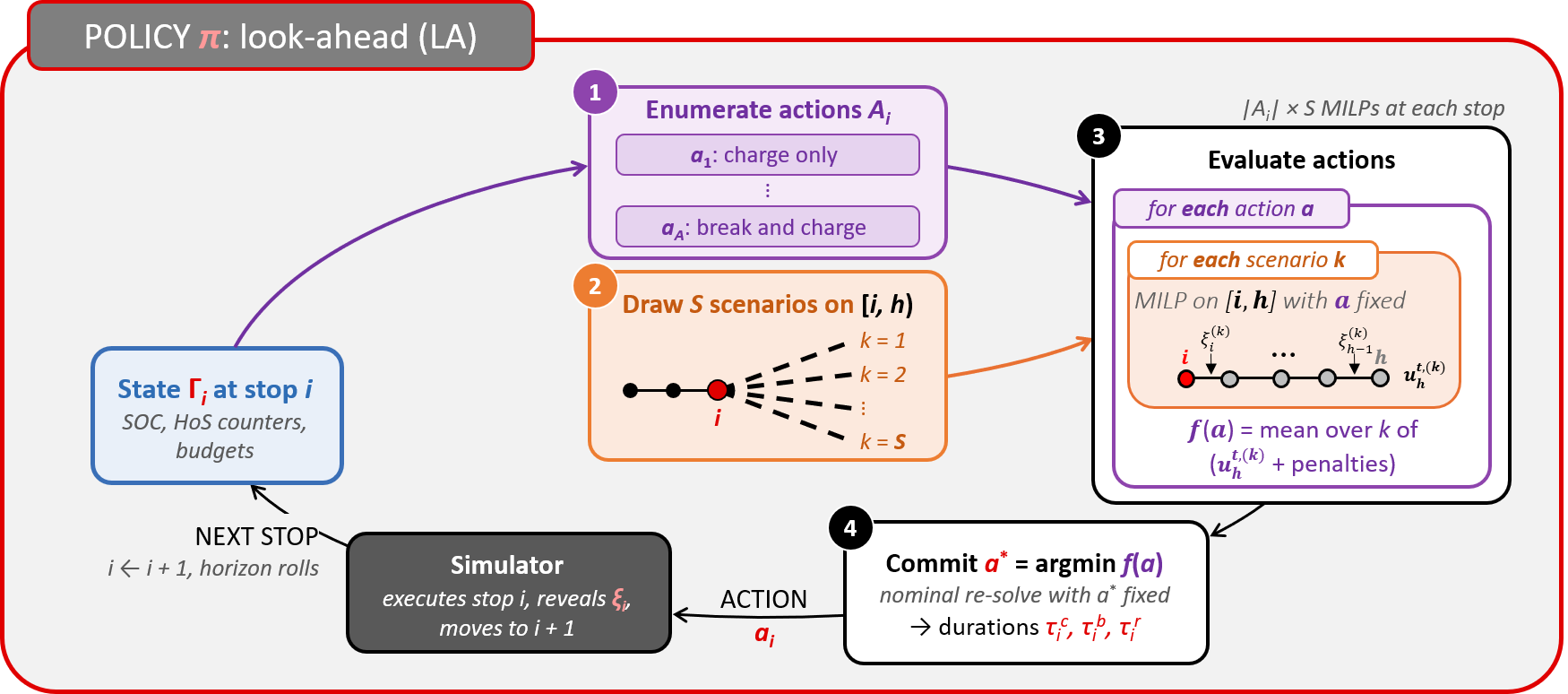}
    \caption{The rolling-horizon look-ahead policy at one decision point. Each structurally feasible action is scored by solving the truncated look-ahead model over $[i,h]$ under $S$ travel-time scenarios. The best action is selected, its durations are determined by solving the MILP again, and the horizon rolls forward to the next stop.}
    \label{fig:RH}
\end{figure}

The LA policy is a stochastic direct look-ahead approximation (DLA) applied on a rolling-horizon framework, similar to \citet{alcaraz_online_2022} but with optimization-based evaluation of each action's cost. At each candidate stop, LA solves an approximate model of the remaining route, executes only the action at the current candidate stop, and re-solves at the next candidate stop. This approximate model is the deterministic model of Section \ref{sec:MILP} restricted to stops $i$ through $h$, where $h$ marks the end of the planning horizon. At each stop, the policy executes the following steps, summarized in Figure~\ref{fig:RH}.

1. At each stop, we enumerate the feasible combinations of charging, break, and rest decisions. Their durations are determined in step 4.

2. A horizon endpoint $h > i$ is determined by advancing along the route for a duration of $L$ hours, using the rest requirements to decide which stop is reachable within the horizon. Then, $S$ scenarios are drawn independently for the legs in $[i, h)$, such that for each leg $j \in [i, h)$ and for each scenario $k=1,\dots,S$, we obtain a travel time multiplier $\xi^{(k)}_j$ sampled from the travel-time distribution.

3. For each candidate action $a \in \mathcal{A}_i$ and each scenario $k$, the look-ahead MILP over $[i, h]$ is solved with $a$ fixed at the current stop and with travel times $D^{(k)}_j = D_j \xi^{(k)}_j$. It minimizes arrival time and customer penalties at $h$ subject to the same SOC, HoS, break, rest, and charging constraints as the base model. The score of action $a$ is the average arrival time plus penalties over scenarios $f(a)$, with infeasible scenarios penalized by a large constant.

4. The action $a^{*} = \operatorname*{arg\,min}_{a \in \mathcal{A}_i} f(a)$ is selected, with ties broken in favor of charging ($y=1$). A final MILP re-solve on $[i, h]$ with $a^{*}$ fixed and mean travel times produces the activity durations $(\tau^c_i, \tau^b_i, \tau^r_i)$ to be implemented at the current stop. Only these durations at stop $i$ are implemented; the remainder of the look-ahead solution is discarded. The realized travel time to the next stop is then drawn by the simulator and the state $\Gamma_{i+1}$ is updated accordingly.


\subsection{Greedy heuristic} \label{sec:greedy}

To provide a rule-based baseline, we implement a \emph{greedy} policy that mimics the behavior of a driver operating without planning tools (see Alg. \ref{alg:greedy}): (i) stop only when forced to (but with a safety margin that evaluates the next leg at the 95\% quantile of the travel-time multiplier for the driving and shift length); (ii) fully charge the battery when stopping at a charging station; and (iii) avoid charging stations known to be busy. Unlike the rolling-horizon policy, the greedy algorithm uses no look-ahead and solves no optimization subproblem: it evaluates a fixed priority rule at each stop and returns an action immediately. A break is taken during charging if charging lasts long enough to cover it. Finally, service windows are not considered when taking decisions.

\begin{algorithm}[h!]
\footnotesize
\caption{Greedy policy: action at stop $i$}
\label{alg:greedy}
\begin{algorithmic}[1]
\If{the shift budget cannot cover the next leg}
    \State take a daily rest, reduced if the weekly budget allows
\ElsIf{the consecutive-driving budget cannot cover the next leg}
    \State take the shortest legal 30-45-minutes break
\EndIf
\If{stop $i$ is a CS \textbf{and} the remaining energy is insufficient to reach the next CS}
    \State fully charge the battery; if no break or rest is taken, take the shortest legal break
\ElsIf{stop $i$ is a CS \textbf{and} a break or rest is taken \textbf{and} the queue at $i$ is below 80\% of the longest queue on the route}
    \State fully charge the battery
\EndIf
\If{charging during a break}
    \State run the break in parallel with the charge; the stop lasts the longer of the two
\ElsIf{charging before a rest}
    \State charge first, then rest
\EndIf
\end{algorithmic}
\end{algorithm}


\subsection{Robust optimization} \label{sec:ro}
The robust policy precomputes the schedule before departure,  without knowing the realized travel times and energy consumption.
We model the problem as a robust optimization (RO) problem \citep{Ben-Tal2002} by taking the worst case on each leg. The bounds on speed give both the worst-case travel time and the worst-case energy consumption of the leg, through $\overline\xi$ and $\underline\xi$.

The two parameters use opposite extremes of the uncertainty interval: the travel time uses the slowest realization, which is unfavorable for elapsed time and the HoS accumulators, while the energy uses the fastest realization, which is unfavorable for state of charge.

Replacing the average values in the deterministic MILP by these worst-case values gives a plan that is feasible for every realization $\xi_i \in {[\underline\xi, \overline\xi]}$. This robust plan fixes all activities and their durations before departure. 


\subsection{Two-stage stochastic program} \label{sec:sp}
The two-stage stochastic program (2SP) separates the decisions according to when they are made. The binary decisions at each stop (charge, break, rest) are first-stage decisions: they are fixed before the uncertainty is revealed and are the same in all scenarios. The durations are second-stage decisions: they adapt to the travel times of each scenario.

Let $k = 1, \ldots, S$ index the scenarios, each one a random realization of the travel time on every leg, drawn independently. The model minimizes the expected objective,
\[
  \min_{y,x,\rho \,\in\, \{0,1\}} \;\; \frac{1}{S}\sum_{k=1}^{S} \bigl(u^{t,(k)}_N(y,x,\rho) +  \sum_{i \in \mathcal C}\beta_i\delta_i^{(k)}\bigr)
\]
subject to the constraints of the deterministic model, written for every scenario with its own travel times and energy consumption values, and subject to additional non-anticipativity constraints.

Only the first-stage binaries are kept for evaluation. In the simulator, at each candidate stop $i$, the policy fixes the binaries, while the durations from $i$ to $N$ are re-optimized, using the realized state $\Gamma_i$ and the mean remaining travel times. Only the activity durations of stop $i$ are executed. If the LP is infeasible, a repair MILP is solved in which activities can be added but not removed (for example, an additional CS stop): it first minimizes the number of added activities, then the arrival time. If the repair also fails, the run is counted as a violation. The plan structure is fixed offline, the durations adapt online, and the number of repairs is reported as a metric.


\subsection{Perfect-hindsight oracle} \label{sec:oracle}
Unlike the methods above, the oracle is not a candidate policy: it is an ex-post performance bound computed once the simulation run is finished, using information no policy could have had while driving.

After the simulation is complete, let $\tilde{D}_0, \tilde{D}_1, \ldots, \tilde{D}_{N-1}$ be the sequence of travel times that were realized on each leg. The oracle solves the full-route MILP of Section~\ref{sec:model} with these values substituted for the mean times $D_i$. Because the realized travel times are fixed and known when the problem is solved, this is a deterministic MILP identical in structure to the original model. With all travel times known in advance, the oracle’s optimal objective value provides a lower bound on the arrival time plus out-of-window penalties achievable by any policy.


\section{Experimental design} \label{sec:exp}
This section presents the experimental setup to support the reproducibility of our results. The code and the instances of all experiments are publicly available at \url{https://github.com/CelinePag/Scheduling-Electric-Truck-Driver}.

\subsection{Parameters}
All experiments share the standard vehicle and operational parameters listed in Table~\ref{tab:params}.

\begin{table}[ht]
\centering
\footnotesize

\caption{Vehicle and operational parameters.}
\label{tab:params}
\begin{tabular}{llr}
\toprule
\textbf{Category} & \textbf{Parameter} & \textbf{Value} \\
\midrule
\multirow{2}{*}{Vehicle}
  & Battery capacity $E^{\mathrm{cap}}$              & 500\,kWh \\
  & Minimum energy level $E^{\min}$                  & $0.2\cdot E^{\mathrm{cap}}$ (100\,kWh) \\
\midrule
\multirow{2}{*}{Charging}
  & Charger power output                             & 350\,kW \\
  & PWL breakpoints (SOC)                            & 0\%, 80\%, 100\% \\
\midrule
\multirow{5}{*}{Operations}
  & Average speed                                    & 80\,km/h \\
  & Customer service time                            & 30\,min \\
  & Repositioning time for seq.\ activities at a CS    & 5\,min \\
  & Maneuver time at CS and rest areas          & 10\,min \\
  & Out-of-window penalty $\beta_i$                  & 30\,min \\
\midrule
\multirow{3}{*}{Infrastructure}
  & Average charging station spacing                 & 60\,km \\
  & Charging station or rest areas spacing           & $<$25\,km \\
  & Queuing delay at CS (lognormal)                   & $\mu = 10$\,min, $\sigma = 8$\,min \\
\bottomrule
\end{tabular}
\end{table}

Charging station spacing and charger power output are based on  Regulation (EU) 2023/1804, which mandates charging stations for heavy-duty vehicles every 60 km on the TEN-T core network by 2030, and mandates charger power higher than 350 kW. The energy consumption rate (ECR) as a function of speed $v$ (km/h) is modeled following \citet{gao_estimating_2025} and calibrated using verified consumption values from constructors. The ECR curve is increasing and convex in speed.

The multipliers $\xi_i$ of \eqref{eq:multiplier} follows a capped shifted-lognormal distribution $\xi_i = \min\!\bigl(\underline\xi + Y_i,\ \overline\xi\bigr)$, where $Y_i$ is lognormal such that $E[\xi]=1$, and the fixed bounds are $\underline\xi = V^{\mathrm{nom}}/90 \approx 0.889$ (speed limits) and $\overline\xi = V^{\mathrm{nom}}/50 = 1.6$ (a leg-average congestion floor). These same bounds $[\underline\xi,\overline\xi]$ define the uncertainty sets used by the robust policy of Section~\ref{sec:ro}. The realized energy consumption on each leg follows from the ECR curve at the implied speed. The realized coefficient of variation lies within the range reported for day-to-day travel-time variability on motorways \citep{van_lint_monitoring_2005, tu_impact_2007}. Note that multipliers are drawn independently across legs. This ignores the spatial correlation of congestion, which typically affects several consecutive legs.

\subsection{Benchmark instances}

Each instance models a single long-haul corridor, informed by real-life data from freight operators. Customer stops are randomly placed around cluster centers located along the corridor. We extend existing benchmark instances developed by \citet{steffen} by adding customer time window. We first solve the deterministic model using average travel times. Each customer’s service start time in this solution becomes the midpoint of its time window, which extends equally before and after this time by a randomly sampled amount.

The instances combine three route-length classes (short, 800--1\,200\,km; medium, 1\,500--2\,500\,km; long, 3\,000--4\,000\,km), three customer-count classes (few, 1--3; medium, 4--6; many, 7--15) and four time-window classes (none, tight, medium and large, whose half-widths are drawn from $U[0.5,1.0]$, $U[1.0,3.0]$ and $U[3.0,6.0]$\,h). Each combination of route length, customer count, and time-window class contains 25 independently generated instances, giving a total of $3 \times 3 \times 4 \times 25 = 900$ instances. The number of candidate stops averages 50 on the short routes, 96 on the medium routes and 167 on the long routes, of which roughly one third are CS and the remainder are rest-area nodes.

\section{Computational results} \label{sec:results}
The experiments reported in this section were conducted using Gurobi 12.0.2 on a computer equipped with an Intel(R) Xeon(R) Gold 6244 CPU @ 3.60GHz processor and 384 GB of RAM. The HoS constraints of the MILP model have been validated against existing benchmarks as reported in \ref{sec:validation}.
Each instance is simulated in the discrete event simulator using all policies (Greedy, RO, LA, 2SP). Results are then assessed against the perfect-hindsight oracle. Every offline optimization model (RO, 2SP, and the oracle) was solved with Gurobi using a relative optimality-gap tolerance of 0.5\,\% and a time limit of 7\,200\,s. No time limit is issued for the online models. LA uses a 24\,h horizon and 25 scenarios; 2SP uses 25 scenarios.

\subsection{Runtime}
Table~\ref{tab:runtime} summarizes the computation times of each method used in the study. The oracle problem is solved to optimality for all short and medium instances, but not on all long instances, where the dual bound stops improving for about a third of the routes (maximum 7\% gap). Long-route gaps in Table~\ref{tab:gap-simplified} are therefore measured relative to the best incumbent solutions rather than proven optima.

\begin{table}[htbp]
\centering
\footnotesize
\caption{Average computation times by method and route length instance class.}
\label{tab:runtime}
\footnotesize
\begin{tabular}{lcccccc}
\toprule
& \multicolumn{3}{c}{\textbf{Offline solve (s)}} & \multicolumn{3}{c}{\textbf{Per-stop decision (s)}}\\
\cmidrule(lr){2-4}\cmidrule(lr){5-7}
\textbf{Method} & Short & Medium & Long & Short & Medium & Long\\
\midrule
RO & 14.5 & 2086.7 & 7144.2 & -- & -- & -- \\
2SP (25S) & 238.6 & 6290.1 & 7207.2 & 0.37 & 0.83 & 0.53 \\
Greedy & -- & -- & -- & 0.00 & 0.00 & 0.00 \\
LA (25S-24h) & -- & -- & -- & 43.33 & 83.71 & 90.81 \\
\bottomrule
\end{tabular}
\end{table}

RO and 2SP reach the time limit on the long routes and are not solved to proven optimality. The unsolved RO runs end with a mean gap of 3.96\% and the unsolved 2SP runs with a mean gap of 14.25\%.
LA's computation time per decision point grows only modestly with route length. The relevant criterion is whether one decision fits inside the driving time between two decision points, and at the charger spacing mandated for the TEN-T core network, that interval is around forty minutes, which leaves enough time.

\subsection{Policy performance}

\begin{figure}[htbp!]
    \centering
    \includegraphics[width=\linewidth]{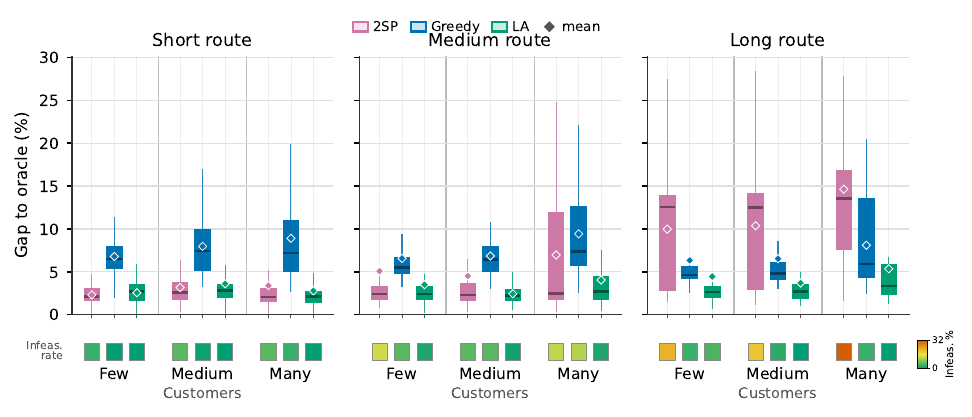}
    \caption{Distribution of the gap to the oracle, by route class, customer count, method (color) and aggregated over time-window class. Boxes span the interquartile range, whiskers 1.5\,IQR. The heat strip below each panel indicates the infeasibility rate.}
    \label{fig:resultsgap}
\end{figure}

Table~\ref{tab:gap-simplified} reports mean gaps with and without time-window penalties for all policies. Figure~\ref{fig:resultsgap} shows the gap distributions, excluding RO because its much larger gaps make it difficult to compare the other policies.

\begin{table}[htbp]
\centering
\footnotesize
\caption{
Mean gap to the oracle (\%) by route class, customer count, and method, averaged over 100 instances per row. Values include time-window penalties; parentheses show gaps based on route duration alone.
}
\label{tab:gap-simplified}
\begin{tabular}{ll c cccc}
\toprule
\multirow{2}{*}{\textbf{\small Route}} & \multirow{2}{*}{\textbf{\small Cust.}} & \multirow{2}{*}{\textbf{Oracle (h)}} &
\multicolumn{4}{c}{\textbf{Gap to Oracle \%}} \\
\cmidrule(lr){4-7}
 & & & RO & 2SP & Greedy & LA \\
\midrule
\multirow{3}{*}{\small Short} & {\small Few} & 26.3 & 22.1~{\scriptsize(20.5)} & 2.3~{\scriptsize(2.2)} & 6.7~{\scriptsize(5.8)} & 2.5~{\scriptsize(2.5)} \\
 & {\small Medium} & 27.9 & 27.7~{\scriptsize(24.0)} & 3.2~{\scriptsize(2.8)} & 8.0~{\scriptsize(5.8)} & 3.3~{\scriptsize(3.2)} \\
 & {\small Many} & 31.0 & 36.2~{\scriptsize(27.2)} & 3.4~{\scriptsize(2.9)} & 8.9~{\scriptsize(5.2)} & 2.8~{\scriptsize(2.3)} \\
\midrule
\multirow{3}{*}{\small Medium} & {\small Few} & 55.3 & 34.9~{\scriptsize(33.8)} & 5.1~{\scriptsize(4.9)} & 6.5~{\scriptsize(6.0)} & 3.4~{\scriptsize(3.3)} \\
 & {\small Medium} & 56.2 & 33.5~{\scriptsize(30.6)} & 4.5~{\scriptsize(4.0)} & 6.8~{\scriptsize(5.3)} & 2.4~{\scriptsize(2.0)} \\
 & {\small Many} & 60.0 & 33.9~{\scriptsize(28.2)} & 6.9~{\scriptsize(5.7)} & 9.4~{\scriptsize(6.3)} & 4.1~{\scriptsize(2.8)} \\
\midrule
\multirow{3}{*}{\small Long} & {\small Few} & 104.5 & 35.7~{\scriptsize(35.0)} & 10.0~{\scriptsize(9.6)} & 6.1~{\scriptsize(5.8)} & 3.8~{\scriptsize(3.7)} \\
 & {\small Medium} & 104.2 & 35.5~{\scriptsize(33.9)} & 10.4~{\scriptsize(9.6)} & 6.3~{\scriptsize(5.7)} & 3.7~{\scriptsize(3.4)} \\
 & {\small Many} & 106.4 & 35.4~{\scriptsize(32.1)} & 14.6~{\scriptsize(13.0)} & 7.8~{\scriptsize(6.5)} & 5.2~{\scriptsize(4.6)} \\
\bottomrule
\end{tabular}
\end{table}

Across all instances, the two-stage stochastic plan (2SP), the look-ahead policy (LA), and the greedy policy attain the smallest gaps to the oracle, while the robust policy is the most conservative.
While 2SP performs well on the short routes, where a sample of 25 scenarios over the whole horizon appears to capture the relevant uncertainty adequately, it falls behind on the long routes. Greedy and LA have a relatively stable gap across route-distance classes.

A substantial part of the gap for instances with many customers comes from time-window penalties rather than slower routing. RO's gap changes little when the penalty is removed, indicating that its poorer performance mainly reflects longer route durations rather than missed time windows.

\subsection{Policy reliability}

The gap of each policy to the oracle is computed only from feasible runs and therefore does not reflect the frequency of infeasibility. The infeasibility rate of each policy is highlighted in Figure~\ref{fig:resultsgap} and Table~\ref{tab:feasibility}. An infeasible run occurs when the policy chooses an action that results in the truck being stranded or the drivers violating HoS regulations.

\begin{table}[h!]
\centering
\footnotesize
\caption{Share of infeasible runs, through either an HoS breach or a stranding, and the window miss rate for all methods.  ``Not opt.'' is the share of runs returned at the time limit without a proven optimum, and ``Opt.\ gap'' the mean final MIP gap over those solves alone.}
\label{tab:feasibility}
\begin{tabular}{lcccc}
\toprule
\textbf{Method} & \textbf{Infeasible (\%)} & \textbf{TW miss (\%)} & \textbf{Not opt. (\%)} & \textbf{Opt. gap (\%)}\\
\midrule
Greedy & 4.4 & 35.1 & -- & -- \\
RO & 0.0 & 60.9 & 38.5 & 4.2 \\
LA & 1.2 & 8.8 & -- & -- \\
2SP & 13.9 & 16.8 & 56.2 & 12.1 \\
\bottomrule
\end{tabular}%
\end{table}

By construction, RO is never infeasible, because it accounts for the worst case before departure, but it has the lowest time-window compliance in the study.
The two-stage plan fixes its activity structure and adjusts only activity durations. So, when a travel-time realization requires an additional charging stop, no adjustment of durations can supply it. That is why it has the highest stranding rate, and why it invokes its repair step in 96\% of the runs.
The greedy heuristic has a medium infeasibility rate because stopping only when forced leaves little flexibility to accommodate unexpected conditions.
The look-ahead policy offers the best balance between feasibility and time-window compliance, making it a promising option for operational use.

\subsection{The effect of uncertainty} \label{sec:vss}
To measure the effect of uncertainty on a schedule that does not anticipate it, we solve the expected-value (EV) deterministic MILP, in which every leg takes its average travel time.
We then simulate the EV schedule both without modification and with an additional safeguard. Before leaving a stop, we evaluate the next leg at the $95$th percentile of the travel-time multiplier for the time-related constraints and at its $5$th percentile for energy. If either the driving, shift, or SOC constraints would be violated before the next opportunity to act (the next charging station for energy, the next stop for HoS), we insert the cheapest preventive action at the current stop, in the order: parallel break upgrade, break, charge-to-cover, rest. The safeguard modifies only the current stop; the precomputed EV plan remains unchanged at subsequent stops.

Table~\ref{tab:vss_outcome} reports the outcome of both modes over the $600$ short and medium route instances.

\begin{table}[htbp]
\centering
\caption{Execution of the EV plan, with and without the safeguard. \emph{SOC} and \emph{HoS} split the infeasibility rate by the constraint that was violated. \emph{Route completed} shows the proportion of the route completed before an infeasibility occurred, averaged over the halted runs; \emph{Gap} is the gap to the hindsight oracle, averaged over completed runs. 300 instances per route class.}
\label{tab:vss_outcome}
\resizebox{\textwidth}{!}{%
\begin{tabular}{llccccc}
\toprule
\textbf{Route} & \textbf{Method} & \textbf{Infeasible (\%)} & \textbf{SOC (\%)} & \textbf{HoS (\%)} & \textbf{Route completed (\%)} & \textbf{Gap (\%)} \\
\midrule
Short & EV & 96 & 91 & 5 & 62 & 0.2 \\
 & EV sup. & 11 & 10 & 2 & 56 & 5.5 \\
Medium & EV & 100 & 93 & 6 & 34 & 0.2 \\
 & EV sup. & 28 & 22 & 5 & 66 & 5.1 \\
\midrule
All routes & EV & 98 & 92 & 6 & 50 & 0.2 \\
 & EV sup. & 20 & 16 & 4 & 60 & 5.4 \\
\bottomrule
\end{tabular}
}
\end{table}

We observe that the EV schedule becomes infeasible in almost all simulated runs, mainly due to charging infeasibility. Introducing a safeguard that inserts additional stops whenever the next leg is deemed too risky reduces the infeasibility rate, especially SOC infeasibility, but it also increases the gap to the oracle substantially, with slightly worse performance than the greedy policy.
Overall, this analysis supports explicitly accounting for uncertainty to improve schedule reliability and route performance.

\subsection{Look-ahead configuration}
\label{sec:la-config}
\begin{figure} [h!]
    \centering
    \includegraphics[width=1\linewidth]{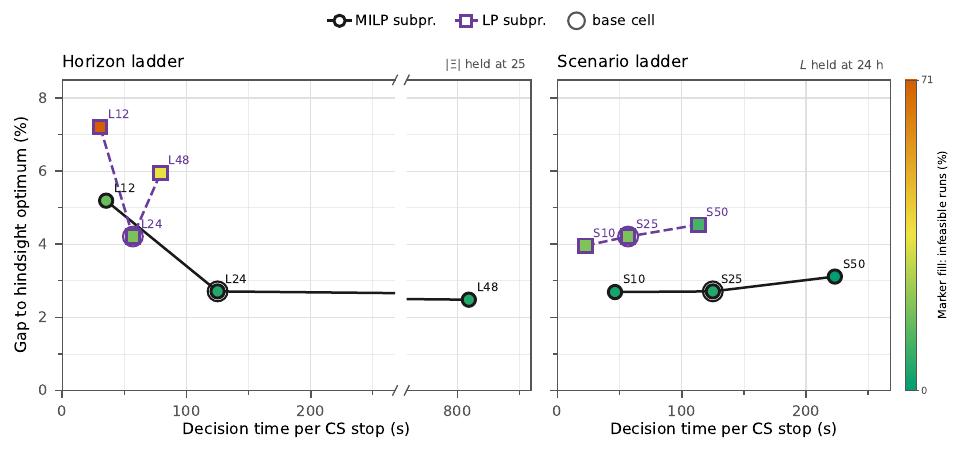}
    \caption{Look-ahead configuration analysis.}
    \label{fig:resultsLA}
\end{figure}

As the LA policy provides the best results, we investigate its parameter settings. Figure~\ref{fig:resultsLA} examines three choices: how far ahead each subproblem looks, how many scenarios it averages over, and whether the subproblems are solved as MILPs (or could be solved as their LP relaxations for a speedup in decision time). A total of 32 randomly selected instances are evaluated for each configuration, half drawn from the medium-route class and half from the long-route class. The left panel keeps the number of scenarios at 25 and varies the horizon between L12, L24 and L48. The right panel keeps the horizon to 24h and varies the number of scenarios between S10, S25 and S50. The base cell corresponds to the 25 scenarios and 24h horizon configuration used in Section~\ref{sec:results}.

While solving the subproblems as LP relaxations allows for a substantial reduction in computation time per decision, it also increases the gap to the oracle by almost 2\%, making this LA configuration comparable in performance to the greedy algorithm. For both the MILP and LP variants, reducing the horizon behaves as expected: a 12\,h horizon does not cover a full shift ahead and performs substantially worse in both objective gap and feasibility rate. Conversely, increasing the horizon to 48h only slightly reduces the gap for the MILP-based LA policy, while  increasing computation time sevenfold. In the other panel, increasing the number of scenarios in the subproblem does not reduce the gap but modestly improves reliability: more scenarios increase the chance of sampling and anticipating an extreme realization that could happen in the discrete-event simulator. Overall, solving the full MILP subproblems with a 24\,h horizon and 25 scenarios provides an efficient configuration.

\section{Managerial and investment insights}
\label{sec:additional_protocol}
The analyses below use instances from all three route classes, with few or many customers and either no time windows or tight time windows.

\subsection{Sensitivity to charging infrastructure and technology}
\label{sec:sensitivity}

\begin{figure}[htbp]
    \centering
    \includegraphics[width=\linewidth]{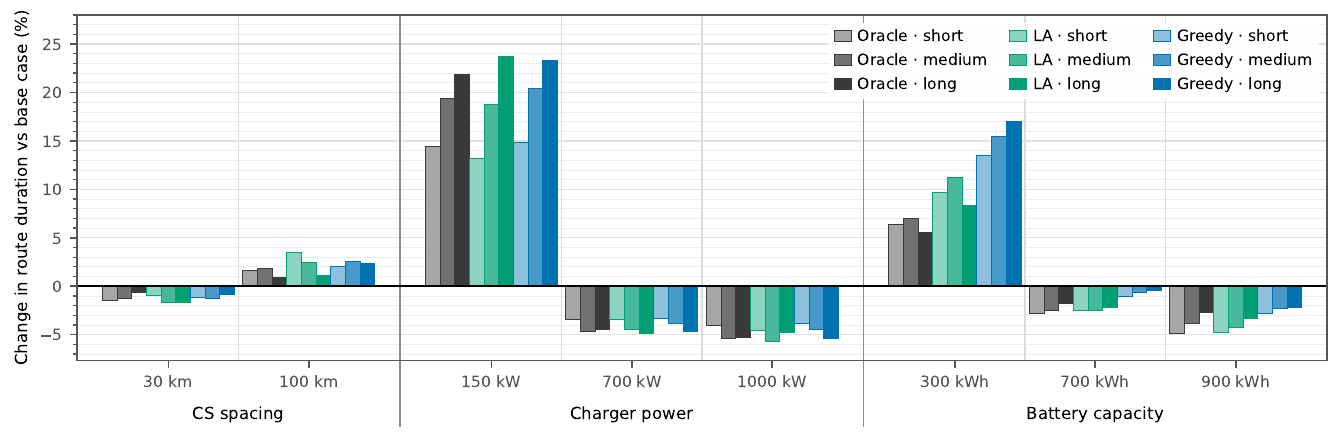}
    \caption{One-at-a-time sensitivity of mean route duration to the charging infrastructure, relative to the base case (500\,kWh battery, 350\,kW charger every 60\,km), over the paired instances.}
    \label{fig:sens}
\end{figure}

The base case uses a 500\,kWh battery, a 350\,kW charger, and charging stations every 60\,km as mandated for the TEN-T core network by Regulation~(EU) 2023/1804. Figure~\ref{fig:sens} varies these three parameters one at a time, showing the paired change in route duration for the two online policies and for the hindsight benchmark, grouped by route class.

A main observation is that charger power has a substantially greater effect on route duration than station density.
At the mandated spacing, the corridor is already sufficiently served by charging stations, so halving their spacing offers little benefit. Similarly, increasing station spacing to the 100km mandated CS density along the TEN-T secondary road network has little impact on route duration.
However, charger power greatly influences route duration. It directly determines the time required to charge the battery and, therefore, how much charging can be completed during a 45-minute break. A low-power charger may require charging beyond the mandatory break, extending the stop. A higher-power charger may allow for the battery to be fully charged during the break, substantially reducing charging-related delays. Above the threshold, further increases in charging power yield diminishing returns. The implication for investment is that adding more low-power chargers offers limited benefits, whereas a less dense network of higher-power chargers can achieve similar route durations to a denser network under the tested conditions.

In addition, a larger battery allows driving between mandatory breaks without an additional charging stop, while a small battery may require recharging before the end of a 4.5-hour driving period. Then, charger power determines whether charging during the break provides enough energy for the next 4.5-hour driving period or whether an additional stop is needed.

\begin{figure}[hbtp]
    \centering
    \includegraphics[width=0.8\linewidth]{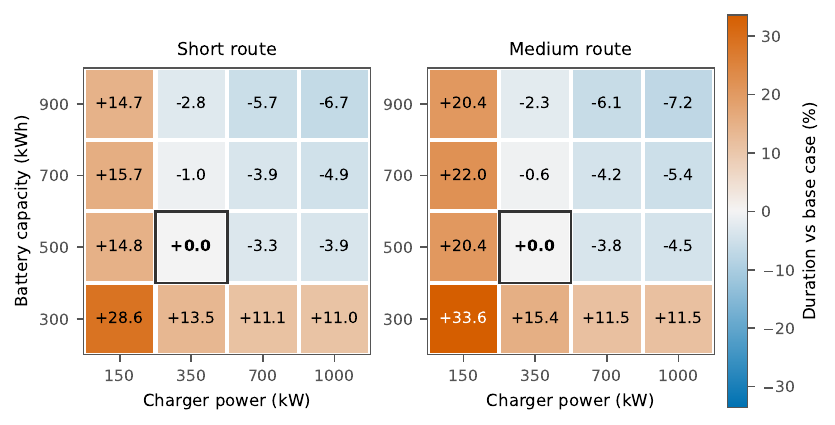}
    \caption{Battery capacity against charger power, short and medium routes. Each cell is the mean paired change in Greedy route duration against the base case (500\,kWh, 350\,kW).}
    \label{fig:grid}
\end{figure}

A practical target is a charging power that allows the energy needed for 4.5 hours of driving to be replenished during a 45-minute break, provided the battery has sufficient capacity, a relationship we now examine.
Figure \ref{fig:grid} shows how combinations of charging power and battery capacity affect route duration, capturing interactions not examined in the separate sensitivity analyses. We use the Greedy policy for this analysis and restrict the experiments to short and medium routes. When evaluated on route duration alone, Greedy performs close to LA (Table~\ref{tab:gap-simplified}) and captures the main sensitivity patterns in Figure~\ref{fig:sens}. It also requires no optimization solves, keeping the evaluation of 1,800 simulated routes computationally manageable.

We observe that larger batteries and faster charging cannot fully compensate for each other. Low charging power extends charging beyond mandatory breaks, even with a large battery. A small battery requires additional stops, even with fast charging, adding access and maneuvering time. Keeping route durations low therefore requires both sufficient battery capacity and charging power.

\subsection{Comparison with diesel trucks}
\label{sec:diesel}

\begin{figure}[htbp!]
    \centering
    \includegraphics[width=\linewidth]{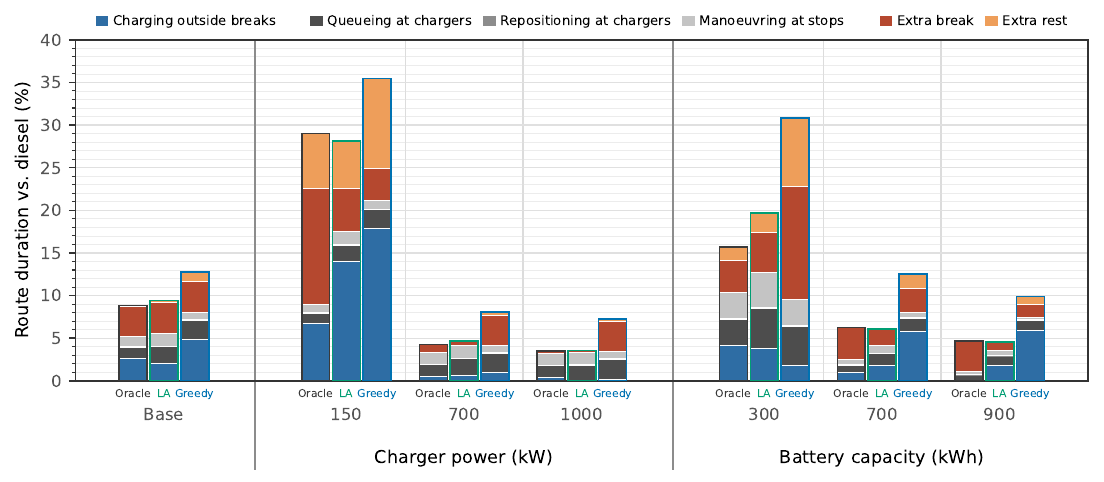}
    \caption{Electrification penalty in route duration, per method and variant. Each EV method is compared against its diesel equivalent.}
    \label{fig:diesel}
\end{figure}

We compare electric and diesel trucks on the same benchmark instances, using the same scheduling policies, driver regulations, and customer time windows. For diesel trucks, energy constraints are removed and charging stations remain available as rest locations. Figure~\ref{fig:diesel} shows the increase in route duration for electric trucks and its main operational components.

At the base settings, electric routes take roughly 10\% longer than diesel routes, of which queuing and maneuvering account for about 40\% of this additional time. The remainder is split between charging beyond mandatory breaks and additional charging and break stops.
Under unfavorable conditions, typically low charging power or small batteries, delays can trigger an additional daily rest, adding at least nine hours to the route.

High charging power reduces the time penalty to below 5\% for LA. The remaining delays mainly come from queuing and additional stops required by the 500 kWh battery. These penalties are well below the 16 to 32\% premium reported by \citet{cheng_is_2024} for US interstate corridors. The difference partly reflects the US hours-of-service rules, which require a single 30-minute break per 8 hours of driving and therefore offer fewer opportunities to charge during mandatory breaks than the EU 45-minute break after 4.5 hours.

\section{Conclusion} \label{section:conclusion}

This paper studied the joint scheduling of an electric-truck driver's activities and the truck's charging on prescribed multi-day routes, under EU hours-of-service regulation and uncertain traveltimes. We formulated a sequential decision problem and compared policies representing different planning approaches, ranging from fixing a schedule before departure to re-planning at every stop. The policies were evaluated in a discrete-event simulator over 900 route instances against a perfect-hindsight benchmark.

The rolling-horizon look-ahead policy offered the best balance between route duration, feasibility, and customer time-window compliance. On feasible runs, its average objective gaps to the hindsight benchmark were approximately 2-5\% across instance classes. Schedules optimized for average travel times became infeasible in almost all simulated runs. These findings support updating schedules en route as travel conditions become known.

Mandatory breaks provide opportunities to charge, but charging outside breaks and rests, as well as additional station visits, still add time relative to diesel. With 350\,kW chargers every every 60\,km, consistent with the 2030 requirements of the Alternative Fuels Infrastructure Regulation (AFIR) for the core TEN-T network \citep{eu_afir_2023}, electric routes take about 10\% longer. This exceeds the diesel-equivalent durations reported for single-day routes in Germany \citep{brockmann_break-and-charge_2025}, but is below the 16-32\% penalties reported for US interstate corridors \citep{cheng_is_2024}, where HoS regulations offer fewer charging opportunities during mandatory breaks. Queuing and maneuvering account for about 40\% of the additional time, highlighting the importance of station access and charging speed. With chargers of 700\,kW or more, the penalty falls below 5\% for the look-ahead policy.

Moreover, charging power and battery capacity had a greater effect on route duration than station density within the tested range. The main constraints are the number of necessary charging stops and their durations, rather than the distance to the next station.
Both sufficient charging power and battery capacity are needed: larger batteries cannot fully offset slow charging, while faster charging cannot eliminate stops required by a small battery. Once charging fits within mandatory breaks, further increases in power offer limited time savings.

These results have implications for the actors involved in the electrification of long-haul trucking. The large share of delays caused by queuing and maneuvering highlights the importance of charging-station layout and accessibility, alongside the number of available high-power charging points.
In economic terms, since driver costs represent about a third of the cost of operating a heavy truck \citep{cnr_driving_2017}, a  10\% increase in route duration adds roughly 3-4\% to operating costs through driver time alone. Comparisons between electric and diesel trucks should account for such differences. Higher charging power can reduce these additional costs, but its deployment depends on access to sufficient grid capacity \citep{pagnier_charging_2026}.

Several extensions could address the limitations of this study.
The model excludes overnight charging at depots or parking areas, which could reduce route durations as infrastructure develops \citep{shoman_battery_2023}. Incorporating correlated travel times, updated traffic forecasts, and uncertain queues at public charging stations would also improve operational realism. Dedicated label-setting algorithms or decision policies learned through machine learning could reduce computation times, making frequent re-planning more practical on longer routes.

\appendix
\setcounter{table}{0}
\section{Complete formulation of the deterministic MILP} \label{section:appendix1}
This appendix gives the constraints of the deterministic model that are only summarized in Section~\ref{sec:MILP}.

\subsection{Resource constraints} \label{sec:app_res}

Constraint~\eqref{eq:anyactivity} sets $v_i = 1$ whenever a charge, a break, or a rest takes place at a stop of $\mathcal S$.
\begin{equation}
    \tfrac{1}{2}(y_i + \rho_i + x_i) \leq v_i \leq y_i + \rho_i + x_i, \qquad i \in \mathcal{S} \label{eq:anyactivity}
 \end{equation}

The change in resources during a stop depends on how the time spent at the stop is used. We first define the working time $\omega_i$ spent at stop $i$. It is defined at customer stops in \eqref{eq:omega_C}, and at CS or rest stops in \eqref{eq:omega_S}.

\begin{alignat}{2}
    \omega_i &= S_i, &\qquad& i \in \mathcal{C} \label{eq:omega_C}\\
    \omega_i &= M_i^{stop} v_i + Q_i y_i + (\tau_i^c - g_i) + M_i^{seq} \sigma_i, &\qquad& i \in \mathcal{S} \label{eq:omega_S}
\end{alignat}
with $y_i = \tau_i^c = g_i = \sigma_i = 0$ at rest areas. Following the classification of Section~\ref{sec:res_constraints}, the time spent at the stop is the sum of the working time, the credited break duration and the rest duration:
\begin{equation}
    d_i = \omega_i + \hat\tau_i^b + \tau_i^r, \qquad i \in \mathcal I \label{eq:decomp}
\end{equation}

The consecutive driving time is reset by a full break, the second part of a split break, or a daily rest:
\begin{equation}
    \kappa_i = x^{b45}_i + x^{b30}_i + \rho^{r1}_i + \rho^{r2}_i, \qquad i \in \mathcal I \label{eq:kappa}
\end{equation}

Table~\ref{tab:resources} instantiates the transition \eqref{eq:G_trans} and the windows \eqref{eq:G_win} for the six resources $k \in \mathcal G$. Time and energy are never reset ($\theta^k_i = 0$). The consecutive driving time is reset by any qualifying break or rest ($\kappa_i = 1$), and the three shift counters by a daily rest ($\rho_i = 1$). The window of the shift driving time depends on the extension flag $z_i$ (\ref{sec:app_budget}), and that of the shift length on the type of rest starting at stop $i$: $T^{spr}_1$ before a regular rest, $T^{spr}_2$ otherwise.

\begin{table}[htbp]
\centering
\footnotesize
\caption{Resources of the problem. $\Delta^k_i$: change along leg $i$; $\alpha^k_i$: change during stop $i$; $\theta^k_i$: reset indicator; window $[\underline u^k, \overline u^k_i]$, checked upon arrival (lower bound) and before the reset (upper bound); $M^k$: largest attainable value, used in the linearization \eqref{eq:G_lin}. }
\label{tab:resources}
\resizebox{\textwidth}{!}{%
\begin{tabular}{lccccc}
\toprule
Resource $k$ & $\Delta^k_i$ & $\alpha^k_i$ & $\theta^k_i$ & Window & $M^k$ \\
\midrule
Time ($t$) &  $D_i$ & $d_i$ & ${0}$ & ${[0, \infty)}$, soft windows \eqref{eq:tw_soft} & -- \\
Energy level ($e$)  & $-E_i$ & ${\alpha^e_i \geq 0,\ \alpha^e_i = 0 \text{ if } i \notin \mathcal K}$ & ${0}$ & $[E^{\min}, E^{cap}]$ & -- \\
Consecutive driving ($c$)  & $D_i$ & $0$ & $\kappa_i$ & $[0,\ T^{drv}_{cons}]$ & $T^{drv}_{cons}$ \\
Shift driving ($sd$)  & $D_i$ & $0$ & $\rho_i$ & $[0,\ T^{drv}_{sh1} + (T^{drv}_{sh2} - T^{drv}_{sh1})\, z_i]$ & $T^{drv}_{sh2}$ \\
Shift working ($sw$)  & $D_i$ & $\omega_i$ & $\rho_i$ & $[0, \infty)$ & $T^{spr}_2$ \\
Shift length ($p$) & $D_i$ & $\omega_i + \hat\tau^b_i$ & $\rho_i$ & $[0,\ T^{spr}_2 - (T^{spr}_2 - T^{spr}_1)\, \rho^{r1}_i]$ & $T^{spr}_2$ \\
\bottomrule
\end{tabular}}
\end{table}

The amount removed by a reset, $\ell^k_i = \theta^k_i(u^k_i + \alpha^k_i)$, is the product of a binary and a bounded continuous variable. For the four resettable resources $\mathcal G^{rst} = \{c, sd, sw, p\}$, it is linearized using the largest attainable value $M^k$ of Table~\ref{tab:resources}:
\begin{alignat}{2}
    \ell^k_i &\leq M^k \theta^k_i, \qquad \ell^k_i \leq u^k_i + \alpha^k_i, \qquad \ell^k_i \geq u^k_i + \alpha^k_i - M^k(1 - \theta^k_i), &\qquad& k \in \mathcal G^{rst},\ i \in \mathcal I
    \label{eq:G_lin}
\end{alignat}

When the model is solved from a stop $i > 0$, as in the policies of Section~\ref{sec:method}, the resources, the split-break flag, and the counters $n^{r2}_i$ and $n^{\epsilon}_i$ start from their values in the state $\Gamma_i$.

\subsection{Piecewise linear charging function} \label{sec:app_pwl}
Following \citet{montoya_electric_2017}, the charging function $\mathcal T(\cdot)$ in \eqref{eq:chg_fn} is encoded with a convex-combination formulation. Constraints~\eqref{eq:pwl_ea}--\eqref{eq:pwl_ed} express the arrival and departure energy levels at each CS stop as convex combinations of the $R+1$ breakpoints $(\bar E_r, \mathcal T_r)$ of Figure~\ref{fig:pwl}, and constraint~\eqref{eq:pwl_tauc} gives the charging duration as the difference in cumulative charging time between the departure and arrival energy levels. Constraints~\eqref{eq:pwl_ca} normalize the weights, constraints~\eqref{eq:sos2_sa} select exactly one active segment for each energy level, and constraints~\eqref{eq:sos2_lo}--\eqref{eq:sos2_hi} restrict non-zero weights to the two breakpoints of that segment, for both arrival ($\nu=a$) and departure ($\nu=d$).
\begin{alignat}{2}
    u_i^e &= \sum_{r \in \mathcal{R}} \lambda_{i,r}^{a}\,\bar{E}_r, &\qquad& i \in \mathcal{K} \label{eq:pwl_ea}\\
    u_i^e + \alpha_i^e &= \sum_{r \in \mathcal{R}} \lambda_{i,r}^{d}\,\bar{E}_r, &\qquad& i \in \mathcal{K} \label{eq:pwl_ed}\\
    \tau_i^c &= \sum_{r \in \mathcal{R}} \lambda_{i,r}^{d}\,\mathcal{T}_r - \sum_{r \in \mathcal{R}} \lambda_{i,r}^{a}\,\mathcal{T}_r, &\qquad& i \in \mathcal{K} \label{eq:pwl_tauc}\\
    \sum_{r \in \mathcal{R}} \lambda_{i,r}^{a} &= 1, \qquad \sum_{r \in \mathcal{R}} \lambda_{i,r}^{d} = 1, &\qquad& i \in \mathcal{K} \label{eq:pwl_ca}\\
    \sum_{r=1}^{R} \mu_{i,r}^{a} &= 1, \qquad \sum_{r=1}^{R} \mu_{i,r}^{d} = 1, &\qquad& i \in \mathcal{K} \label{eq:sos2_sa}\\
    \lambda_{i,0}^{\nu} &\leq \mu_{i,1}^{\nu}, &\qquad& i \in \mathcal{K},\ \nu \in \{a,d\} \label{eq:sos2_lo}\\
    \lambda_{i,r}^{\nu} &\leq \mu_{i,r}^{\nu} + \mu_{i,r+1}^{\nu}, &\qquad& i \in \mathcal{K},\ \nu \in \{a,d\},\ r = 1,\ldots,R-1 \label{eq:sos2_mid}\\
    \lambda_{i,R}^{\nu} &\leq \mu_{i,R}^{\nu}, &\qquad& i \in \mathcal{K},\ \nu \in \{a,d\} \label{eq:sos2_hi}
\end{alignat}

\subsection{Credited charging time and activity flag} \label{sec:app_credit}
Constraints~\eqref{eq:pi1}--\eqref{eq:pi3} linearize \eqref{eq:g}: they force $g_i = \tau_i^c$ when a break is declared and runs in parallel with the charge ($x_i = 1$, $\sigma_i = 0$), and $g_i = 0$ otherwise.
\begin{alignat}{2}
    g_i &\leq \tau_i^c, \qquad g_i \leq \mathcal T_R (1- \sigma_i), \qquad g_i \leq \mathcal T_R\, x_i, &\qquad& i \in \mathcal{K} \label{eq:pi1}\\
    g_i &\geq \tau_i^c - \mathcal T_R\, \sigma_i - \mathcal T_R (1-x_i), &\qquad& i \in \mathcal{K} \label{eq:pi3}\\
    g_i &= 0, &\qquad& i \in \mathcal I \setminus \mathcal K \label{eq:pi0}
\end{alignat}

\subsection{Break and rest durations} \label{sec:app_dur}
Constraints~\eqref{eq:brk_ub}--\eqref{eq:rst_ub} force the break and rest durations to zero when no corresponding activity is declared, with $M$ a sufficiently large constant. No break or rest is permitted at the origin or at the destination: $x_0 = \rho_0 = x_N = \rho_N = 0$.
\begin{alignat}{2}
    \tau_i^b &\leq M\, x_i, &\qquad& i \in \mathcal{I} \label{eq:brk_ub}\\
    \tau_i^r &\leq M\, \rho_i, &\qquad& i \in \mathcal{I} \label{eq:rst_ub}
\end{alignat}

\subsection{Split breaks} \label{sec:app_split}
EU regulation allows the 45\,min break to be replaced by a split break taken in two parts: a first part of at least 15\,min followed by a second part of at least 30\,min, in that order. The binary $\phi_i$ tracks whether the first part has been taken since the last consecutive-driving reset. Constraint~\eqref{eq:split_ord} allows the second part only if the first part was taken at an earlier stop. Constraints~\eqref{eq:phi1}--\eqref{eq:phi3} propagate $\phi$ between stops: it is set to 1 when a first part is taken without a reset, and cleared to 0 by any consecutive-driving reset (a full break, the second part of a split break, or a rest).
\begin{alignat}{2}
    x_i^{b30} &\leq \phi_i, &\qquad& i \in \mathcal{I} \label{eq:split_ord}\\
    \phi_{i+1} &\geq \phi_i + x_i^{b15} - \kappa_i, &\qquad& i \in \mathcal{I}\setminus\{N\} \label{eq:phi1}\\
    \phi_{i+1} &\leq \phi_i + x_i^{b15}, &\qquad& i \in \mathcal{I}\setminus\{N\} \label{eq:phi2}\\
    \phi_{i+1} &\leq 1 - \kappa_i, &\qquad& i \in \mathcal{I}\setminus\{N\} \label{eq:phi3}
\end{alignat}

\subsection{Weekly budgets and extended shifts} \label{sec:app_budget}
Constraint~\eqref{eq:r2_lim} allows at most $\bar\rho$ reduced daily rests, where $n^{r2}_0$ is the number of reduced rests used before the start of the model ($n^{r2}_0 = 0$ for the whole route). The extension flag $z_i$, which sets the window of the shift driving time in Table~\ref{tab:resources}, persists within a shift and can only be cleared by a rest \eqref{eq:z_prop}. Constraints~\eqref{eq:q_def}--\eqref{eq:ext_budget} charge one unit of the budget $\bar\epsilon$ per extended shift, the term $z_N$ covers an unfinished final shift, and $n^{\epsilon}_0$ counts the extensions used before the start of the model.
\begin{alignat}{2}
    \sum_{i \in \mathcal{I}} \rho_i^{r2} &\leq \bar{\rho} - n^{r2}_0 && \label{eq:r2_lim}\\
    z_{i+1} &\geq z_i - \rho_i, &\qquad& i \in \mathcal{I}\setminus\{N\} \label{eq:z_prop}\\
    q_i &\geq z_i + \rho_i - 1, &\qquad& i \in \mathcal{I} \label{eq:q_def}\\
    \sum_{i \in \mathcal I} q_i + z_N &\leq \bar\epsilon - n^{\epsilon}_0 && \label{eq:ext_budget}
\end{alignat}

\section{Validation on TDSP benchmark instances}
\label{sec:validation}

In order to validate the HoS constraints of our model, we evaluate the 40 R15-PGLT benchmark instances made available by \citet{garaix_label-setting_2024}\footnote{\url{https://emse.fr/~garaix/TruckDriverSchedule/Expert_Systems/}}, which comprise fixed customer sequences with 2--14 customers, per-stop service times (including a loading operation at the origin depot), hard time windows, and all durations rounded to multiples of 15~minutes.  We compare against the published optima of their \emph{no-night} configuration, which enforces exactly the daily provisions of Regulation~(EC) No~561/2006 and Directive 2002/15/EC considered in this paper, without the night-work rule.

Since these are diesel instances, the benchmark exercises the HoS machinery of our model in isolation: we disable the battery ($E_i = 0$,$\mathcal K = \emptyset$) and reduce all maneuver, queue, and out-of-window penalty terms to zero, with time windows enforced as hard constraints ($\delta_i = 0$). Furthermore, the reference model allows breaks and rests to preempt driving and service at arbitrary points. We emulate this on the 15-minute by inserting rest-area nodes ($\mathcal L$) every 15~minutes of driving and by splitting each service operation into 15-minute segments.

Our formulation, solved with Gurobi to zero optimality gap, reproduces the published optimal objective exactly on all instances, with solve times below 64~s (median below 1~s) against instance sizes of up to 180 stops after discretization.

\section*{CRediT authorship contribution statement}
\noindent
\textbf{Céline Pagnier:} Conceptualization, Data curation, Formal analysis, Investigation, Methodology, Software, Validation, Visualization, Writing -- original draft.
\textbf{Margaux Nattaf:} Conceptualization, Formal analysis, Methodology, Writing -- review \& editing.
\textbf{Marie-Laure Espinouse:} Conceptualization, Formal analysis, Methodology, Writing -- review \& editing.
\textbf{Cyrille Briand:} Conceptualization, Formal analysis, Methodology, Writing -- review \& editing.
\textbf{Steffen J. Bakker:} Conceptualization, Formal analysis, Methodology, Supervision, Writing -- review \& editing.

\section*{Acknowledgements}
\noindent
This paper was prepared as a part of the Norwegian Research Centre for Energy Transition Studies (FME NTRANS, p-nr: 296205), funded by the Research Council of Norway.

\section*{Declaration of generative AI and AI-assisted technologies in the manuscript preparation process}
\noindent
During the preparation of this work the authors used ChatGPT and Claude in order to suggest alternative formulations for individual sentences, and used Claude Code to assist with plotting, debugging and code cleaning. After using those tools/services, the authors reviewed and edited the content as needed and take full responsibility for the content of the publication.

\section*{Data availability}
The code and the instances used in this paper are available at \url{https://github.com/CelinePag/Scheduling-Electric-Truck-Driver}.

\bibliography{paper4}

\end{document}